# Structure-Dependent Lithium Storage Mechanisms and Capacity-Evolution Behavior of COF Anodes

Haoze Ren,[a] Hao Guo,[a] Su Li,[b] Johari Dramiga,[a] Jeremy Wang,[a, c] Dang D Nguyen,[a] Yiman Xu,[a] Ryan Thorpe,[c] Srinivas Rangarajan,[a] Mark A. Snyder,*[a] Elsa Reichmanis*[a]

[a] Department of Chemical and Biomolecular Engineering, Lehigh University, Bethlehem, PA, 18015, United States

[b] Department of Mechanical Engineering, Stony Brook University, Stony Brook, New York, United States

[c] Institute for Functional Materials and Devices, Lehigh University, Bethlehem, PA, 18015, United States

*Corresponding Author: Elsa Reichmanis, elr420@lehigh.edu

# Abstract

Ion-coupled charge storage in covalent organic frameworks (COFs) requires both ionic and electronic access to internal redox sites. How particle architecture and cycling history jointly regulate this access, however, remains poorly understood. Here, 1,3,5-tris(4-aminophenyl)benzene – terephthaldehyde (TAPB-PDA) COFs with globular and rosette morphologies reveal spatial and temporal constraints on lithium-storage site utilization. Lithium interacts with both imine units and aromatic domains, while pore-channel orientation influences access to these internal sites. Globular particles exhibit greater ion permeability and lower electrochemical polarization than rosette particles, despite their more compact morphology. Prolonged cycling produces a persistent increase in electrode electronic conductivity alongside enhanced low-potential, diffusion-controlled storage, supporting progressive utilization of initially underused framework domains. Electronic-structure calculations suggest that retained lithium sustains electronic connectivity after delithiation. These findings identify electrochemical accessibility as a property shaped by particle architecture and cycling history, providing a mechanistic basis for understanding capacity activation in porous organic electrodes.

# 1. Introduction

Redox-active covalent organic frameworks (COFs) offer molecularly defined platforms for studying ion-coupled electrochemical processes in crystalline porous organic solids.[1-3] Their periodic skeletons, tunable pore environments, and chemically programmable redox units make it possible to correlate framework structure with charge compensation, ion migration, and redox-site utilization.[4, 5] However, key scientific questions remain open. Specifically, to what extent can working ions access redox-active domains within a crystalline porous framework during electrochemical operation, and is this ion-addressable fraction fixed by the pristine structure, or is it dynamically reshaped by repeated redox cycling? For layered two-dimensional COFs, this question spans both spatial and temporal dimensions. Spatially, ordered pore channels, π-stacked sheets, and anisotropic transport pathways can make ion access strongly dependent on particle architecture.[6, 7] Temporally, repeated electrochemical cycling may alter internal transport resistance and progressively change the fraction of the framework that is accessible to ions.[8, 9] Understanding both dimensions is essential for moving beyond static descriptions of redox sites toward a framework-level picture of ion transport in porous organic electrodes.

Morphology provides a direct entry point for probing the spatial dimension of ion accessibility.[10, 11] In many ion-mediated electrochemical materials, particle architectures with larger exposed surface areas are expected to promote faster electrolyte contact, ion access, and active-site utilization.[12] It remains unclear whether this intuitive relationship applies to layered COFs, since their stacked-sheet structures create directional pore channels in which external particle surface and internal ion-transport pathways may not scale in a straightforward manner. This distinction is not merely semantic: increasing electrolyte-exposed surface without increasing effective ion flux through the framework channels may amplify parasitic electrochemical reactions at particle/electrolyte interfaces, compromising the stability of the electrode system.[10, 13] Thus, the key unresolved issue is not whether morphology changes the exposed surface of a COF particle, but whether it changes the ion flux through framework channels that address internal redox domains. *Resolving this distinction requires a model system in which framework chemistry is held constant while particle architecture is deliberately varied*.

The temporal dimension of ion accessibility is equally important but less directly understood. In ion-coupled electrochemical systems, repeated redox cycling can serve as a probe of whether ion access is static or progressively expands into initially underutilized framework domains.[14] This question is especially relevant to porous organic electrodes, where capacity often increases over extended cycling and is commonly described broadly as electrochemical activation, yet the microscopic process being activated remains unclear.[15-18] Such activation may arise from electrolyte penetration, interfacial reconstruction, changes in electronic or ionic transport, structural rearrangement, or progressive participation of previously inaccessible framework domains.[19-24] Distinguishing among these possibilities is essential for determining whether ion accessibility is merely prescribed by the pristine framework structure or can evolve as a history-dependent property during electrochemical operation.

Here, we use imine-linked 1,3,5-tris(4-aminophenyl)benzene – terephthaldehyde (TAPB-PDA) COFs with identical chemical structures but distinct globular and rosette morphologies to examine ion accessibility and redox-sites utilization across both spatial and temporal dimensions. Raman, density functional theory (DFT), and UV-vis spectroscopy first identify the involvement of imine units and aromatic domains in lithium-framework interactions, establishing the chemical basis for examining how these redox-sites become electrochemically accessible. Ion-permeation measurements, structural characterization, and transport simulations then reveal how pore-channel orientation and accessibility contribute to the initial transport advantage of the globular morphology. During prolonged cycling, persistent improvements in electronic transport accompany increased low-potential, diffusion-controlled storage, supporting progressive utilization of initially underutilized internal redox-sites. As electronic limitations are alleviated, the exposed surface of rosette morphology becomes effectively utilized. However, at lower currents, Coulombic efficiency and surface chemical analysis indicate a greater contribution from interfacial side reactions in the rosette electrode, which offset this accessibility advantage. These findings connect the chemical identity of lithium storage sites with their spatial and cycling-dependent temporal accessibility, showing how electronic transport and interfacial reactivity determine the capacity ultimately realized in layered COF electrodes.

# 2. Results and Discussion

## 2.1 Material Synthesis and Ion-Framework Interactions

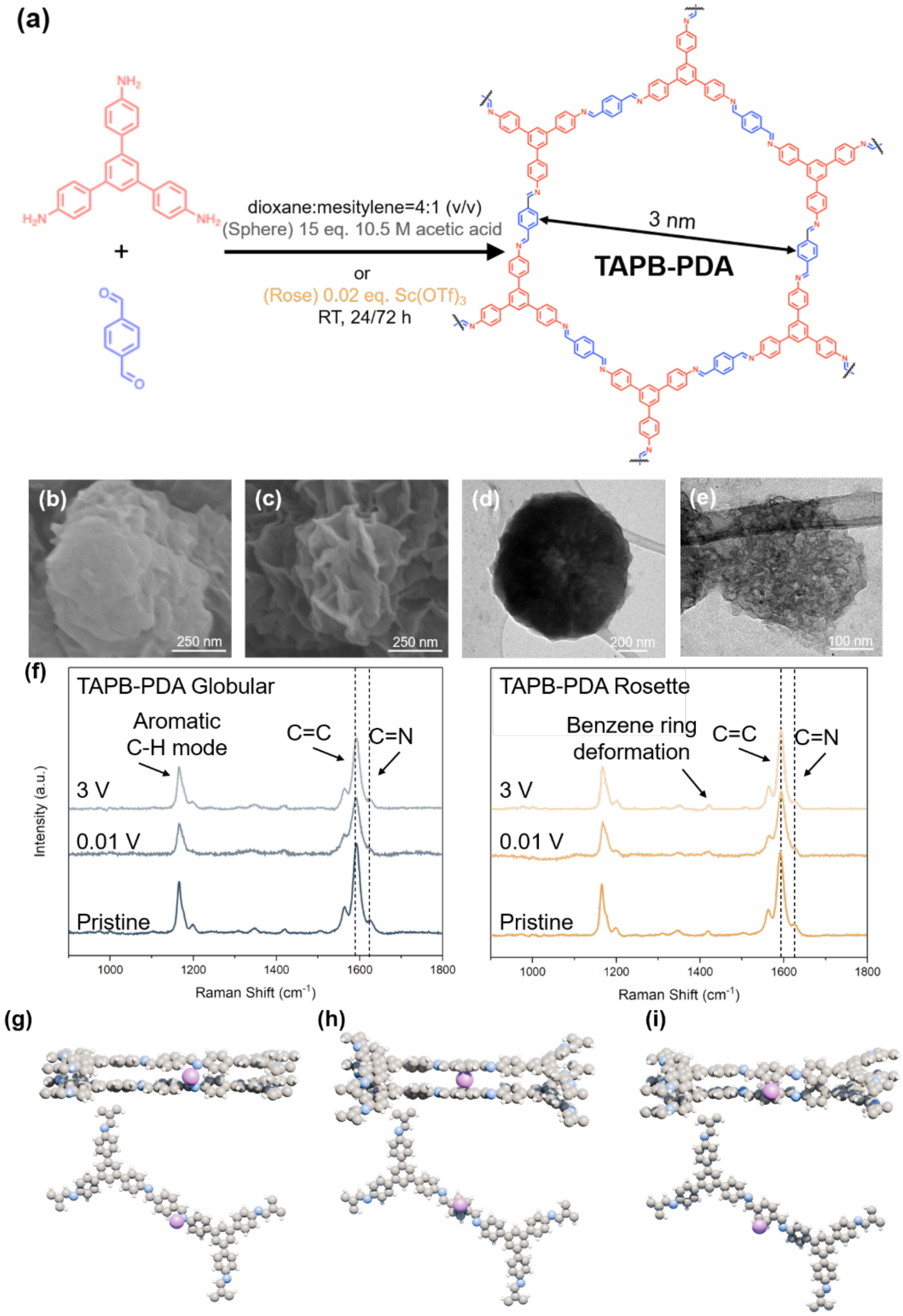

**Figure 1**. (a) Schematic of TAPB-PDA COF synthesis using acetic acid and $Sc(OTf)_3$ as the catalyst. SEM images for (b) TAPB-PDA globular particle and (c) TAPB-PDA rosette particle. TEM images for (d) TAPB-PDA globular particle and (e) TAPB-PDA rosette particle. (f) Raman spectra for COF-carboxymethyl cellulose (CMC) thin films at different voltage. (g-i) DFT optimized binding configurations of ions within in TAPB-PDA framework, shown in side (top) and top (bottom) views.

TAPB-PDA COFs with distinct particle architectures were synthesized using two alternative catalytic conditions while keeping the framework chemistry consistent. In **Figure 1a**, the TAPB-PDA globular COF was prepared with 15 eq. of 10.5 M acetic acid, calculated relative to the amino groups of TAPB, whereas the TAPB-PDA rosette COF was obtained with 0.02 eq. of $Sc(OTf)_3$. Apart from the catalyst, the same monomers, solvent composition, reaction temperature, reaction time and post-synthetic treatment were used. Scanning electron microscopy (SEM) images show that the acetic-acid derived sample consists of globular particles with a slightly wrinkled surface (**Figure 1b**), while that accessed using $Sc(OTf)_3$ as the catalyst forms rosette particles assembled from randomly stacked two-dimensional sheets (**Figure 1c**). Transmission electron microscopy (TEM) further confirmed that the globular particles are dense solids with a lightly corrugated surface, whereas the rosette particles have a more open and loosely packed morphology (**Figure 1d, e**). Thus, these two TAPB-PDA COFs provide a pair of chemically matched materials for examining how particle morphology, as a spatial parameter, affects cation access in layered COF particles.

Fourier-transform infrared (FTIR) spectra show strong absorption bands centered at approximately 1595 and 1621 $cm^{-1}$ assigned to imine C=C, and C=N stretching vibrations, respectively, confirming framework formation in both COFs (DFT-computed values of 1587 $cm^{-1}$ and 1621 $cm^{-1}$) (**Figure S1, Table S1**).[25] A weak band near 1690 $cm^{-1}$ is assigned to residual formyl groups associated with terminal functionalities and/or framework defects.[26] The comparable intensity of this band in the two samples suggests similar defect concentrations in the globular and rosette TAPB-PDA COFs.[27] Powder x-ray diffraction (PXRD) patterns of the purified COF frameworks demonstrate that the characteristic (100) reflection of TAPB-PDA was retained in both COFs (**Figure S2**). The higher-order reflections are weak or absent, indicating low overall crystallinity.[28] Peak-area fitting gives estimated crystalline fractions of approximately 10% for the globular COF and approximately 5% for the rosette materials.

To probe the electrochemical induced interaction between the TAPB-PDA COFs and $Li^+$, carboxymethyl cellulose (CMC)-bound COF films were examined in a two-electrode configuration by Raman spectroscopy before and after electrochemical polarization. The electrodes were first held at 0.01 V vs. $Li^+/Li$ to drive electrochemical reduction and $Li^+$ uptake and were then held at 3 V to promote re-oxidation and $Li^+$ release. Ball-milling COF with CMC to prepare the composite films did not disrupt the globular or rosette particle architectures (**Figure S3**). After mixing with CMC, the characteristic TAPB-PDA COF Raman bands of the at 1163 $cm^{-1}$ (aromatic C-H modes, DFT-computed: 1175 cm-1), 1419 $cm^{-1}$ (benzene ring deformation, DFT-computed: 1412 cm-1, and 1591/1625 $cm^{-1}$ (C=C/ C=N vibrations) remain clearly discernible in the pristine electrodes (**Figure 1f**, **S4**, and **Table S1**),[8, 29] providing a suitable platform for tracking electrochemically induced cation-framework interactions.

Upon holding at 0.01 V, the C=C and C=N band intensity decreased, and then partially recovered after holding at 3 V. This reversible electrochemical response indicates that $Li^+$ interacts with both aromatic C=C and imine C=N sites during electrochemical reduction.[16] Besides, Gaussian fitting in the 1500-1680 $cm^{-1}$ region shows that the full width at half maximum (FWHM) increases from 43.3 $cm^{-1}$ in the pristine globular sample to 56.0 $cm^{-1}$ after holding at 0.01 V and decreases to 39.7 $cm^{-1}$ after holding at 3 V. A similar trend is observed for the rosette sample, with values of 42.5, 52.3 and 44.4 $cm^{-1}$, respectively (**Figure S5**). The reversible broadening of this aromatic band is consistent with cation engagement with the π-stacked aromatic domains.[30, 31]

Cation-induced changes in the π-electronic structure of the aromatic framework were probed using ultraviolet-visible (UV-vis) spectroscopy, providing support for the cation-aromatic interactions inferred from Raman (*vide supra*). In salt-free ethylene carbonate (EC)/diethyl carbonate (DEC) solvent, both COFs exhibited a main absorption band near ~295 nm with a shoulder at ~265 nm (**Figure S6**). These features are assigned to framework-centered $\pi$-$\pi^*$ transitions, with contributions from the phenyl units and the imine-linked conjugated segments.[32] After treatment with 1 M $LiPF_6$ in EC/DEC, the major absorption features of both architectures underwent a pronounced blue shift. This shift is consistent with coordination of $Li^+$ cations to imine nitrogen sites, which polarizes the C=N linkage and perturbs electronic coupling across the imine-linked aromatic framework.[33, 34]

DFT calculations of Li intercalation into the COF framework are consistent with these observations. The DFT-computed intercalation energy (Supporting information 1.8, Equation S1) of Li incorporation at the imine site (bridge binding between two imine nitrogen atoms, **Figure 1g**) is -1.1 eV/Li at an applied potential of 0V (with respect to standard lithium electrode (SLE)), while that between the benzene rings (sandwiched between rings in two consecutive layers, **Figure 1h**) is -0.44 eV/Li at the same potential. The intercalation energy for Li incorporation at a benzene site (binding to a single benzene ring, **Figure 1i**) is -0.37 eV/Li at the same applied potential. The exothermicity of these interactions and the significant energy difference between these two sites indicates that intercalation of the COFs by Li is feasible and potentially occurs sequentially across multiple sites in phases.

## 3.2 Spatially-induced Ion Accessibility and Transport

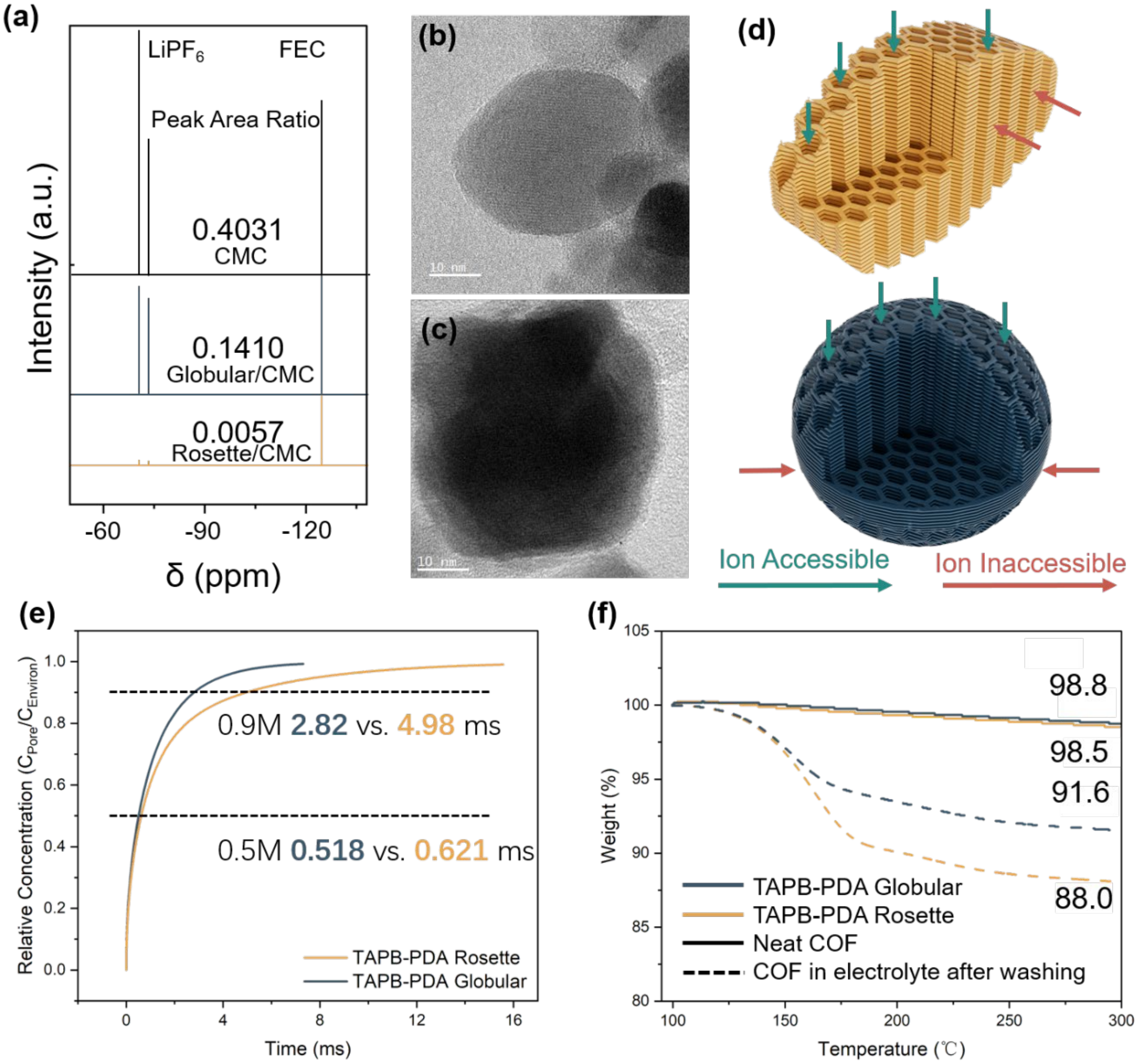

**Figure 2**. (a) NMR $^{19}F$ spectrum for H-cell LH tank solvent after 3 h. TEM images for (b) single flake from TAPB-PDA rosette particle and (c) crystal core from TAPB-PDA globular particle. (d) Schematics for ion diffusion mechanism in rosette flake and globular core. Simulated normalized pore-liquid inventories, F(t), (e) for TAPB-PDA rosette and globular particle with equal dry COF mass. (f) TGA weight residual for TAPB-PDA COFs after electrolyte immerse and washing.

Despite their distinctly different morphologies, spectroscopic analysis (*vide supra*) demonstrates that the chemically identical TAPB-PDA globular and rosette COF particles exhibit similar ion-framework interaction motifs. To identify whether the two morphologies impose different spatial ion transport behavior across COF-containing media, an H-cell experiment was designed using CMC-bound COF-modified cellulose paper as the bridge between two H-cell tanks (**Figure S7**). The right-hand tank (RH) was filled with 10 ml of 1 M $LiPF_6$ in EC/DEC, while the left-hand unit (LH) contained 10 ml of salt-free EC/DEC. The concentration gradient is expected to drive $LiPF_6$ permeation from RH to LH through the modified cellulose bridge.

After 3 h, the liquid collected from LH was analyzed by $^{19}F$ nuclear magnetic resonance (NMR) spectroscopy with a known quantity of fluoroethylene carbonate (FEC) serving as a reference. With untreated cellulose paper as the bridge, the integrated $PF_6^-$/FEC ratio, calculated from the $PF_6^-$ doublet at $\delta$= ca. -69.8 and -71.7 ppm and the FEC resonance at $\delta$ = ca. -122.5 ppm, was 0.157:1 (**Figure S8**). For the CMC-only control, this ratio increased to 0.403:1 (**Figure 2a**), consistent with the ability of polar carboxymethyl/carboxylate groups in CMC-based binders to support ion transport.[35] When TAPB-PDA globular and rosette COFs were incorporated into the CMC-bound cellulose bridge, the $PF_6^-$/FEC ratios were on the order of 0.141:1 and 0.006:1, respectively. Although the COF-containing bridges reduce total permeability relative to the CMC-only control, the globular COF bridge permits substantially greater $LiPF_6$ permeation than its rosette counterpart.

Given that nanostructuring and/or increasing active particle exposed surface area is commonly used to shorten ion diffusion pathways and facilitate interfacial charge transfer in LIB electrode materials,[36, 37] the H-cell results appear counterintuitive. Although the rosette morphology was expected to expose a *larger* external surface area, it exhibited *lower* apparent ion permeability. To investigate the structural origin of this difference, TEM was used to examine the COF morphology at the nano/microscale. Both an individual flake from the TAPB-PDA rosette (**Figure 2b**) and the TAPB-PDA globular particle core (**Figure 2c**) exhibited layered COF domains. Fast Fourier transform (FFT) analysis affords an interlayer stacking distance of ~ 3.3 Å for both samples (**Figure S9**), consistent with previous reported $\pi$-stacked TAPB-PDA COFs.[38, 39]

In the rosette flake, the local stacking axis was approximately parallel to the broad flake faces. This arrangement oriented the intrinsic pore channels along the flake plane, placing their openings predominantly at the edges. The broad faces therefore did not directly expose the channel termini, suggesting that their extensive contact with the electrolyte did not contribute proportionally to access to the internal pore network. These considerations provided a spatial basis for interpreting the lower permeability of the rosette COFs despite its larger expected electrolyte contact area. Morphology-dependent exposure of pore-channel openings could therefore contribute to the observed transport difference (**Figure 2d**).

To further examine the morphology-dependent ion diffusion within TAPB-PDA, time-dependent transient diffusion simulations were performed using a representative rosette flake and globular core (dimension information collected based on **Figure 1b-e**, and **Figure 2b, c**). The globular core exhibited faster pore filling than the rosette alternative under matched-mass conditions (**Figure S10**). The average ion concentration within the pores reached 0.5 M after 0.059 ms for the globular core compared with 0.085 ms for the flake. This difference became more pronounced as filling progressed, reaching the desired 0.9 M in 0.337 ms vs. 0.659 ms for the globular core and the rosette flake, respectively. The spatial concentration profiles showed that regions adjacent to the pore entrances were filled first, followed by a progressive increase in concentration deeper within both morphologies (**Figure S11**). With framework mass and diffusivity held constant, the shorter filling times associated with the globular core support a morphology/nanostructural contribution to the differences in internal accessibility.

To examine whether the transport difference persisted at the particle scale, the COMSOL diffusion simulations were extended from individual flakes and cores to complete rosette and globular particles **(Figure 2e**). The globular particle retained faster pore filling with the average ion concentration reaching 0.5M, and 0.9M in 0.518 and 2.82 ms respectively, compared with 0.6211, and 4.98 ms for the rosette counterpart. These results suggest that the differences in pore accessibility identified at the flake and core scale also influence ion transport within the complete particles.

To experimentally assess ion diffusion in these particles, thermogravimetric analysis (TGA) was used to compare salt retention in both morphologies after electrolyte immersion and solvent washing (**Figure 2f**). The pristine globular and rosette COFs exhibited similar mass losses of 1.2% and 1.5% respectively at 300 ℃. After electrolyte exposure and washing, the corresponding mass losses increased to 8.4% and 12.0%. The lower weight loss indicates lower residual salt content in the globular COF, which demonstrated a more effective salt removal during DEC washing, consistent with more accessible pore-channel openings that allow ions to move more readily with the solvent.

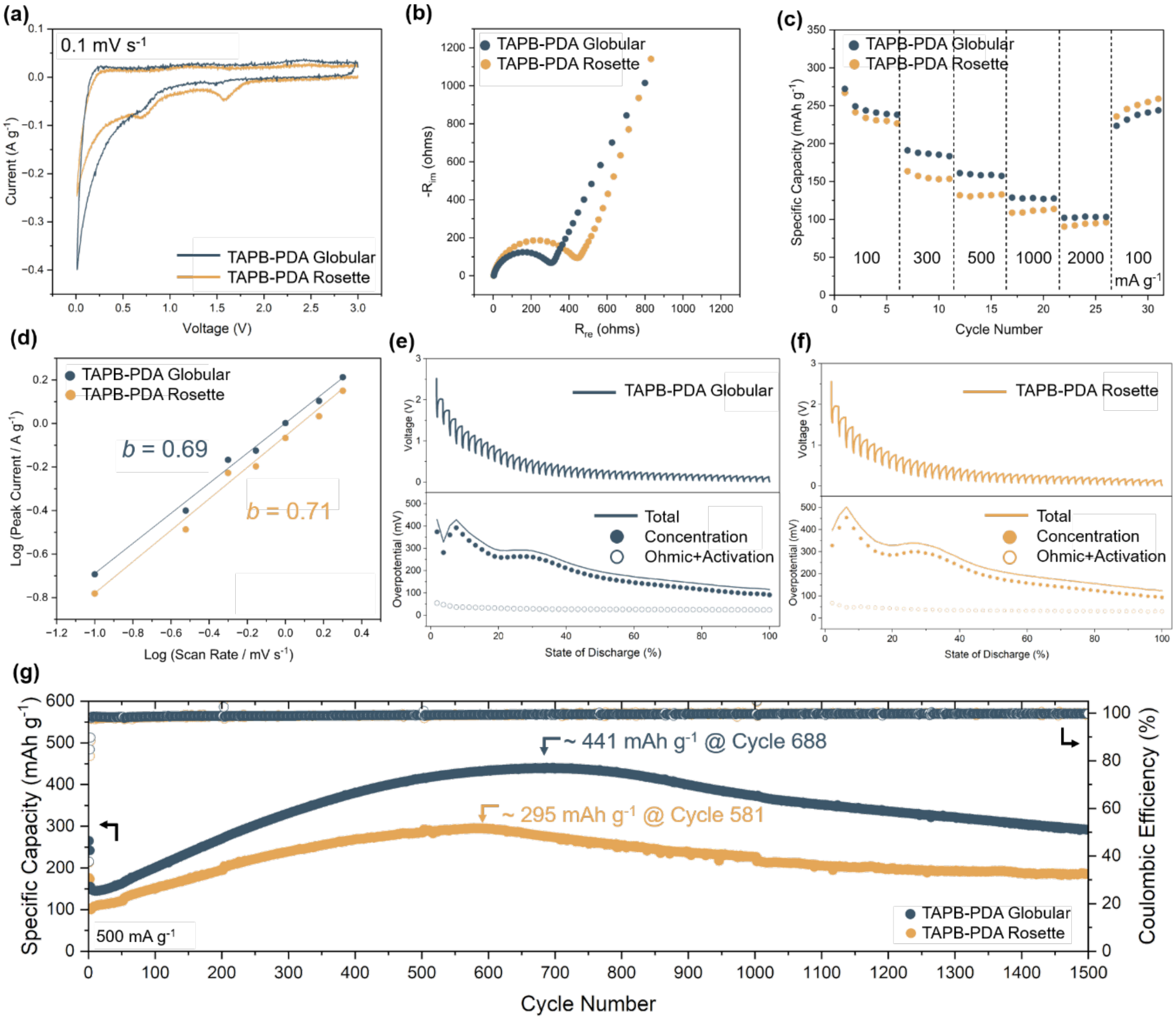

**Figure 3**. (a) CV curves for TAPB-PDA globular and rosette electrodes. (b) Electrochemical impedance spectroscopy Nyquist plots for TAPB-PDA globular and rosette electrodes. (c) Rate performance for TAPB-PDA globular and rosette electrodes. (d) *b*-value delivered from cathodic peaks for TAPB-PDA globular and rosette electrodes. GITT voltage profiles (top) and corresponding overpotential contributions (bottom) of (e) TAPB-PDA Globular, and (f) TAPB-PDA Rosette. (g) Cycling performance for TAPB-PDA globular and rosette electrodes.

To examine whether morphology-dependent ion accessibility translates into electrochemical behavior in an ion-consuming device, TAPB-PDA COFs were formulated into composite anodes with carbon nanotubes (CNTs) and CMC at a mass ratio of 6:3:1. SEM images confirm that ball-milling with CNTs and CMC does not collapse the original globular or rosette particle morphology (**Figure S12**), allowing the electrochemical response to be compared on the basis of particle architecture. The initial electrochemical response was evaluated by cyclic voltammetry (CV) (**Figure 3a**, **Figure S13**). In the first cathodic scan, both TAPB-PDA globular and rosette electrodes showed irreversible reduction peaks at ~ 1.5 V and ~ 0.7 V. These features are assigned to initial electrochemical activation of the composite electrode, accompanied by electrolyte reduction and formation/reconstruction of the solid electrolyte interphase (SEI).[40, 41] After the first cycle, these reduction features disappeared. Importantly, the globular electrode gives substantially higher mass-normalized peak currents than the rosette analog, suggesting that a larger fraction of its framework becomes electrochemically addressable during cycling.

Electrochemical impedance spectroscopy (EIS) provides the kinetic insights of this morphology-induced effect. The freshly assembled cells show a smaller high-medium frequency semicircle for the TAPB-PDA globular electrode than the rosette counterpart (**Figure 3b**), corresponding to a lower charge transfer resistance. This lower resistance indicates that $Li^+$ transport is better coupled with the globular electrode. The low-frequency response of both electrodes lies between an ideal 45° Warburg diffusion and a vertical capacitive response, implying mixed diffusion/capacitive behavior rather than unrestricted semi-infinite diffusion.[42, 43] The practical consequence of this difference was apparent in rate performance (**Figure 3c**). At 500 mA $g^{-1}$, the globular electrode retained an average capacity of 159 mAh $g^{-1}$, which at 2000 mA $g^{-1}$ was 103 mAh $g^{-1}$; whereas the rosette electrode delivered 132 and 94 mAh $g^{-1}$ respectively. This behavior is consistent with the impedance measurement that when $Li^+$ is consumed at redox-sites inside the COF particles, the globular morphology appears to replenish $Li^+$ from the surrounding electrolyte more efficiently, reducing concentration polarization and allowing more internal storage sites to be utilized at high current condition.

Scan rate dependent CV results enabled calculation of the *b*-value, derived from the slope of the plot of log (peak current) vs. log (scan rate). The cathodic *b*-value for TAPB-PDA globular electrode was 0.69, and 0.71 for rosette alternative (**Figure 3d**, and **Figure S14**). Both values indicate mixed kinetics, but the slightly lower *b*-value of the globular analog points to a larger diffusion-controlled contribution. Dunn-type analysis gives the same trend (**Figure S15**, **Table S2**). At 0.1 mV $s^{-1}$, the capacitive contribution for the globular and rosette electrodes is 53.3% and 54.4%, respectively; and the globular electrode remained slightly less capacitive across the full scan-rate range (**Figure S16**). The rosette electrode has the larger surface-like capacitive contribution, yet it delivers lower capacity and poorer rate performance. Higher capacitive character does not translate into better utilization of TAPB-PDA redox-sites. Instead, the globular electrode benefits from diffusion-mediated access to internal framework domains that are less effectively reached in the rosette particles.

To further resolve the impedance response, distribution of relaxation times (DRT) analysis was applied to the EIS spectra in **Figure 3b**.[44-46] DRT deconvolutes overlapping relaxation processes that are compressed into partially merged features in a conventional Nyquist plot. Both electrodes showed three relaxation regimes (**Figure S17**), which are tentatively assigned, from short to long relaxation time, to interfacial/contact charging, charge transfer and ion transport within the porous COF.[47-49] The intermediate relaxation feature of the globular electrode shifts lightly to longer relaxation time, consistent with its weaker surface-dominated response compared with the rosette electrode. This result aligns well with the higher *b*-value and larger capacitive fraction of the rosette electrode, whose flake-assembled morphology provides more electrolyte-exposed near-surface area. By contrast, the long-relaxation time peak is markedly weaker for the globular electrode, indicating lower polarization associated with $Li^+$ transport within the COF particle network. To complement the frequency-domain analysis, galvanostatic intermittent titration technique (GITT) was operated to examine how electrode polarization evolves during discharge (**Figure 3e**, **f**, and **Figure S18**). The globular electrode exhibits a consistently lower total overpotential than the rosette electrode throughout the measured range, indicating lower overall polarization under the GITT conditions. For both electrodes, slow relaxation accounts for the larger contribution to the total overpotential. *This distinction reconciles the kinetic mechanism that rosette particles favor fast near-surface capacitive-controlled charge storage, whereas globular particles better support internal $Li^+$ transport and deeper framework utilization*.

Long-term cycling at 500 mA $g^{-1}$ further separated the morphological properties (**Figure 3g**). Both electrodes displayed gradual capacity activation during the first hundred cycles, but the globular electrode showed a higher initial capacity and reached a higher activated capacity than the rosette analog (155 and 441 mAh $g^{-1}$ vs. 103 and 295 mAh $g^{-1}$, respectively). After 1500 cycles, the globular and rosette electrodes retained 66% and 63% of their activated capacity, respectively. The charge/discharge profiles evolve in a similar manner for both electrodes (**Figure S19**). With continued cycling, the major capacity contribution shifted increasingly toward the low-potential region between 0 and 0.5 V. Based on the Raman/DFT results discussed above, these low-voltage processes are likely associated with $Li^+$ uptake in the aromatic framework domains, including π-stacked regions and/or interaction with the aromatic C=C units.[50] This similarity suggests that the two electrodes share the same underlying storage chemistry, while the spatial morphology controls how fully that chemistry can be accessed. Combined, the electrochemical data show that compared with the rosette nanostructure configuration, TAPB-PDA globular nanoparticles can maintain $Li^+$ supply to internal redox-active domains as the framework consumes $Li^+$ during low-potential storage. In a layered COF electrode, capacity is governed by both electrolyte-exposed surface area, and internal aromatic redox-site transport efficiency. Rosette particles expose more flake surface and therefore deliver slightly stronger capacitive signature, but much of this response remains near the particle exterior. Globular particles provide more effective pore-channel access within the particle, lowering internal ion-transport polarization and enabling a larger fraction of the TAPB-PDA framework to participate in reversible $Li^+$ storage. This morphology-dependent internal accessibility accounts for the higher capacity, better rate performance and more stable activated cycling of the globular electrode as summarized schematically in **Figure 3e**.

To determine whether the Li-framework interactions previously identified (**Figure 1**) occurred in the composite electrodes, *ex situ* FTIR and Raman spectra were collected after discharge (lithiation) to 0.01 V and subsequent charge (delithiation) to 3 V. Both globular and rosette morphologies exhibited qualitatively similar spectral changes. In the FTIR spectra (**Figure S20**), the absorption band assigned to C=N stretching weakened upon discharge and recovered upon charge, whereas the C-N associated band followed the opposite trend. These changes were consistent with the participation of imine units in reversible Li-storage reactions.[51, 52] The Raman band in the aromatic C=C stretching region intensity decreased upon discharge and increased upon charge, indicating a reversible perturbation of the conjugated carbon environment (**Figure S21**).[8] PXRD measurements were subsequently performed on the pristine electrodes and electrodes recovered after cycling in the charged (delithiated) state at 3 V (**Figure S22a**). Both pristine electrodes exhibited a broad diffraction feature center ~ 25°, whereas additional reflections emerged ~ 21.5° and 23° after cycling. The additional reflection at ~ 23° was assigned to expanded π-stacked COF domains.[53] This assignment provides structural support for the $Li^+$ interlayer storage mechanism discussed in **Figure 1**. Consistent with this interpretation, DFT calculations supported that the coexistence of multiple $Li^+$ storage configurations increased the interlayer spacing between π-stacked aromatic domains from 3.48 Å to 3.63 Å (**Figure S22b**). Notably, signature FTIR, Raman, and PXRD bands did not fully return to their pristine states after delithiation to 3 V, suggesting some $Li^+$ may remain trapped in the COF framework.

## 2.3 Temporal Effects on Ion Accessibility and Transport

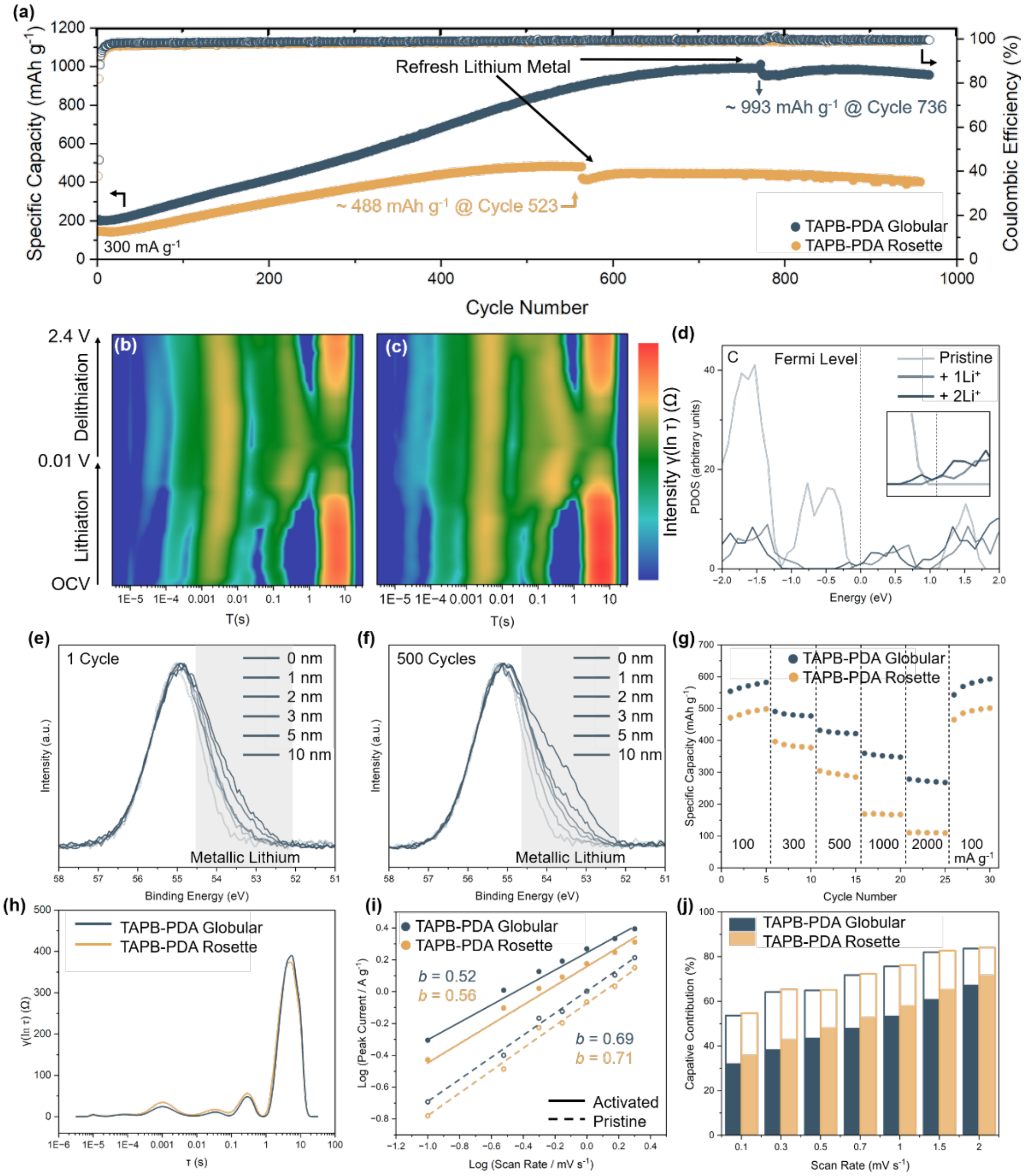

**Figure 4**. (a) Activation process for TAPB-PDA electrodes under 300 mA $g^{-1}$. DRT spectra delivered from *in situ* EIS spectra for (b) TAPB-PDA globular electrode and (c) TAPB-PDA rosette electrode at the first cycle. (d) Carbon-projected density of states (PDOS) of pristine TAPB-PDA and lithiated models containing one or two Li ions. The Fermi level is set to 0 eV and marked by the vertical dashed line. The inset highlights the states near the Fermi level. Depth-resolved Li 1s XPS spectra of TAPB-PDA electrodes after (e) 1 cycle and (f) 500 cycles, measured at sputtering depths of 0-10 nm. (g) Rate performance for TAPB-PDA electrodes after 500 cycles activation at 500 mA $g^{-1}$. (h) DRT spectra for TAPB-PDA electrodes after 500 cycles. (i) Cathodic peak *b*-value for TAPB-PDA electrodes after 500 cycles activation at 500 mA $g^{-1}$ (Dotted lines and hollow circles represent data before activation, taken from **Figure 3d**). (j) Capacitive contribution for TAPB-PDA globular and rosette electrodes under different scanning rates after 500 cycles activation at 500 mA $g^{-1}$ (The hollow areas represent data prior to activation, taken from **Figure S16**).

Beyond the morphology-dependent differences discussed above, both TAPB-PDA electrodes showed sustained capacity growth over several hundred cycles. Such prolonged activation has been reported for COF anodes, but the transport changes underlying this behavior remain unclear.[15, 17, 24, 51, 54-56] At 300 mA $g^{-1}$, the globular electrode increased from an initial capacity of 207 mAh $g^{-1}$ to a maximum of 993 mAh $g^{-1}$ after 736 cycles, corresponding to a 479% increase compared with its initial capacity (**Figure 4a**). The rosette electrode followed a similar progression, increasing from 149 to 488 mAh $g^{-1}$ after 523 cycles. This occurrence of prolonged activation in both morphologies prompted an examination of how repeated lithiation and delithiation affected redox-site accessibility within in the COF.

After reaching the maximum capacities, the cells were disassembled, and the recovered COF electrodes were cleaned for subsequent reassembly into a refreshed cell configuration. Both globular and rosette analogs maintained the activated capacity after refresh which supported a persistent change associated with the COF electrodes.

Potential-resolved EIS measurements were conducted to follow these capacity changes during lithiation and delithiation, and the resulting spectra were analyzed by DRT (**Figure 4b, c**). For both electrodes, the intensity of the long relaxation time peak associated with internal transport decreased during lithiation and reached its minimum at the end of lithiation to 0.01 V.[49] The peak intensity increased during subsequent delithiation but remained below its initial OCV (~2.4 V) value after charging back to the voltage range corresponding to the initial OCV (~2.4 V). Specifically, the long relaxation time peak intensity decreased from 1663.4 Ω to 1000.1 Ω for the TAPB-PDA globular electrode and from 2820.6 Ω to 1364.55 Ω for the TAPB-PDA rosette electrode. The same behavior was observed during the second and fifth monitored cycles within the voltage window from 3 V to 0.01 V (**Figure S22**). COF-CMC electrodes prepared without CNTs exhibited a similar evolution of the long relaxation time response, indicating that this behavior did not require the presence of the conductive additive (**Figure S23**). To clearly visualize the intensity changes within the lithiation/delithiation cycle, the data without logarithmic transformation of the intensity are also presented in **Figure S24** and **S25**. After 500 cycles at 500 mA $g^{-1}$, the long relaxation time DRT peak intensities retained only 39.0% (globular) and 27.4% (rosette) of the respective values in the first cycle (**Figure 4d**). *These combined results linked prolonged activation to a persistent change in the transport-related response*.

The origin of this response required consideration of both ionic and electronic transport.[57] In the preceding COMSOL simulation (**Figure 2f**, and **Figure S10**, **S11**), although ion concentration equilibration was slower for the rosette, both morphologies rapidly reached an average intrapore concentration of 0.9 M under the prescribed simulation conditions. This simulation result described passive ion diffusion not the coupled transport and reaction required for electrochemical storage. $Li^+$ access to an internal site must be accompanied by electron transfer to the redox-sites, insufficient electronic transport may restrict internal site utilization even when the surrounding pores are accessible to electrolyte.[57, 58]

To assess whether COF electrode capacity during the initial cycles was primarily limited by electronic conduction or ion transport, electrodes with different CNT contents and a separate series with a fixed CNT content of 30 wt.% were evaluated using different $LiPF_6$ concentrations ranging from 0.2 M to 1.2 M (**Figure S26**). Both morphologies showed substantially larger capacity improvements upon increasing CNT content vs. salt concentration. The capacity response to CNT content indicated that improving electronic conductivity enabled a larger fraction of the available redox-sites to participate in the imposed charge-discharge timescale.

To track the electronic conductivity evolution alongside the gradual capacity raise during prolonged electrochemical activation, four-point measurements were performed on composite electrodes (**Figure S27**): the electronic conductivity of the globular electrode increased from 0.0064 S $m^{-1}$ in the pristine state to 0.0132 S $m^{-1}$ after 500 cycles; that of the rosette electrode increased from 0.0044 S $m^{-1}$ to 0.0076 S $m^{-1}$. These measurements established an increase in the conductivity of the composite electrodes that persisted after delithiation. Together with the DRT evolution, the CNT content dependence, and the COMSOL ion diffusion simulations, these results support the hypothesis that *improved electronic transport is a contributor to the progressive utilization of internal COF sites*.

The previously observed variation in the intensity of the DRT long relaxation times with lithiation state, alongside the conductivity measurement, suggests that $Li^+$ intercalation may enhance the electronic conductivity of the TAPB-PDA framework. DFT calculations with Heyd–Scuseria–Ernzerhof (HSE) functionals were employed to calculate the electronic structure of pristine and Li-loaded COF. (sSupporting information 1.10). The pristine framework is a semiconductor, its conduction states are empty, and electrons must be supplied to the redox sites (**Figure 4d and S28**). A single Li shifts the valence band by about 1.2 eV relative to the Fermi level and places the Fermi level within a band of C and N $\pi^*$ states. Bader analysis at the Perdew-Burke-Ernzerhof (PBE-D3) level of theory, on the other hand, shows Li donates a charge of +0.9 eV, Li is essentially ionized and its electron is delocalized over the framework. A second Li moves the band edges by only about 0.2 eV, because it enters a band that already has a high density of states. These results indicate that a single Li in a simulation model of two TAPB-PDA layers is enough to move the Fermi level into the conduction band, Li retained after incomplete delithiation or trapped during cycling may account for the sustained enhancement in electronic conductivity over hundreds cycles. Depth-resolved XPS measurements were used to examine the distribution and chemical environment of Li within the cycled electrodes (**Figure 4e**, **f**, and **Figure S29**). The relative intensity of the lower binding energy Li 1s component assigned to metallic Li increased with sputtering depth, indicating a larger metallic Li contribution beneath the electrode surface.[59, 60] This contribution was more pronounced after 500 cycles, consistent with progressive accumulation of metallic Li within the electrode during prolonged cycling.

The DFT calculations, depth-resolved XPS measurements, and conductivity results suggest that lithiation improved electronic transport, while delithiation only partially reversed this improvement. This interpretation accounts qualitatively for the decrease and subsequent incomplete recovery of the long relaxation time peak. Residual lithiation could help maintain electronic conduction within the framework and facilitate electron delivery to previously underutilized internal sites during subsequent cycles. Capacity could therefore increase through greater utilization of existing redox sites without a proportional increase in physical pore accessibility. For both morphologies, prolonged activation was thus associated with a persistent improvement in electronic transport, with retained Li providing a possible microscopic origin.

The electrochemical consequences of activation were examined after 500 cycles at 500 mA $g^{-1}$ using the same cells and test conditions as those used before activation (**Figure 3**). Both electrodes delivered higher capacities across the tested current density range (**Figure 4g**). At 500 mA $g^{-1}$, the average capacity of the globular electrode increased from 159 to 426 mAh $g^{-1}$, while the rosette electrode increased from 132 to 295 mAh $g^{-1}$. The long relaxation time peak intensity decreased from several thousand before activation to ~400 Ω for both electrodes, with nearly identical intensities for both morphologies (**Figure 4h**). CV measurements at 0.1 mV $s^{-1}$ showed a stronger cathodic response between 0.01 V and 0.5 V after activation, consistent with increased charge storage in this low-potential region (**Figure S30**). The cathodic *b*-value decreased from 0.69 to 0.52 for the globular electrode and from 0.71 to 0.56 for the rosette electrode (**Figure 4i**) indicating a greater contribution from diffusion controlled storage. Consistently, the capacitive contribution at 0.1 mV $s^{-1}$ decreased from 53% to 32% for the globular electrode and from 54% to 36% for the rosette electrode. Although the capacitive fraction increased with scan rate in both electrodes, it remained below the corresponding values before activation throughout the measured range (**Figure 4j**).

The increased capacity was therefore accompanied by a larger diffusion-controlled contribution to charge storage. Considered alongside the persistent increase in electronic conductivity and the evolution of the long relaxation time DRT response, this change supports the premise that improved electronic transport could allow redox reactions to proceed at sites that were accessible to electrolyte but insufficiently connected electronically before activation which would increase the diffusion dependent storage contribution. The lower *b*-values and capacitive fractions were thus consistent with improved access to internal storage sites in both morphologies instead of serving as independent measures of increased $Li^{+}$ diffusivity.

## 3. Conclusion

In this work, for the first time, the joint influence of particle architecture and cycling history on the electrochemical accessibility of lithium-storage sites in an organic COF active material was demonstrated. Lithium interacts with imine units and aromatic domains in both morphologies, but the globular architecture provides more effective pore-channel access than the rosette counterpart. The extensive flake surfaces of rosette particles therefore do not translate directly into greater internal-site utilization. Prolonged cycling leads to a sustained increase in electronic conductivity, accompanied by enhanced diffusion-controlled charge storage at lower potentials. These changes support progressive participation of initially underutilized framework domains as electronic conductivity improves with retained lithium accumulation. These findings connect the spatial constraints on ion access with the evolving electronic transport that contributes to capacity activation.

The results highlight that the electrochemical accessibility is an evolving property of porous organic electrodes. The number and chemical identity of redox sites define storage possibilities, while coupled ion and electron transport determines their utilization during operation. This distinction provides a mechanistic basis for interpreting prolonged capacity growth and directs material design toward the combined control of pore-channel access, electronic connectivity, and cycling induced changes. Although the specific activation mechanism may differ among frameworks, the relationship between chemically available sites and their electrochemical participation provides a basis for investigating capacity evolution in other porous redox-active solids. Such an approach connects molecular design with the transport conditions required to realize its storage potential.

## Acknowledgements

This work was performed as part of a Lehigh University Rossin College Innovation Grant entitled “Modern Materials for Ion Separation to Recover Rare Earth Elements and Critical Minerals from Complex Mixtures”. The authors also appreciate partial support in the form of non-Federal funds from Lehigh University through funds associated with the Carl Robert Anderson Chair in Chemical

Engineering. Access to the Materials Characterization Facilities associated with the Lehigh University Institute for Functional Materials and Devices and access to the Professor Israel Wachs group Raman facilities is also appreciated. Portions of this research were conducted on Lehigh University's Research Computing infrastructure partially supported by NSF Award 2019035

## Conflict of Interest

The authors declare no conflict of interest.

## Data Availability Statement

The data that support the findings of this study are available in the supplementary material of this article.

# Supporting Information

# Structure-Dependent Lithium Storage Mechanisms and Capacity-Evolution Behavior of COF Anodes

Haoze Ren,[a] Hao Guo,[a] Su Li,[b] Johari Dramiga,[a] Jeremy Wang,[a, c] Dang D Nguyen,[a] Yiman Xu,[a] Ryan Thorpe,[c] Srinivas Rangarajan,[a] Mark A. Snyder,*[a] Elsa Reichmanis*[a]

[a] Department of Chemical and Biomolecular Engineering, Lehigh University, Bethlehem, PA, 18015, United States

[b] Department of Mechanical Engineering, Stony Brook University, Stony Brook, New York, United States

[c] Institute for Functional Materials and Devices, Lehigh University, Bethlehem, PA, 18015, United States

*Corresponding Author: Elsa Reichmanis, elr420@lehigh.edu

# 1. Experimental

## 1.1 Chemicals

All chemicals were purchased from commercial vendors and used without further purification, including 1,3,5-tris(4-aminophenyl)benzene (TAPB, AmBeed, 97%), terephthaldehyde (PDA, Sigma, 99%), scandium triflate ($Sc(OTf)_3$, Sigma, 99%), glacial acetic acid (Sigma, 99%), dioxane (Sigma, 99%), mesitylene (Sigma, 98%), methanol (Sigma, 99%). Sodium carboxymethyl cellulose (CMC, Da = 90000) was purchased from Sigma-Aldrich (419273). Single walled carbon nanotubes (SWNTs) were purchased from Cheaptubes Inc. Carbon black (Super P) was purchased from MTI. Polyvinylidene difluoride (PVDF; Da = 90 000) was purchased from AME energy (6020). CR2032 coin cell shell was purchased from AME energy. Lithium metal foil was purchased from Honzo Chemical Corp. 1 M $LiPF_6$ in a mixture of ethylene carbonate (EC)/diethyl carbonate (DEC) (1:1 *v/v* %) was purchased from Sigma-Aldrich (746746). Fluoroethylene carbonate (FEC) was purchased from Fisher TCI America. EC was purchased from Sigma-Aldrich (676802). DEC was purchased from Sigma-Aldrich (517135). 99.9% deuterated dimethylsulfoxide (DMSO) was purchased from Sigma-Aldrich. lithium hexafluorophosphate ($LiPF_6$) was purchased from Sigma-Aldrich.

## 1.2 Synthesis of Rosette-Structured TAPB-PDA COF

Rosette-structured TAPB-PDA covalent organic framework (COF) materials were synthesized via Schiff-base condensation between TAPB and PDA using $Sc(OTf)_3$ as the catalyst. In a representative synthesis, TAPB (0.23 mmol) and PDA (0.34 mmol) were added to a 20 mL scintillation vial under a nitrogen atmosphere, followed by the addition of 4.6 mL of a dioxane/mesitylene mixed solvent (4:1 v/v). In a separate vial, $Sc(OTf)_3$ catalyst was dissolved in 4.6 mL of the same solvent mixture to provide catalyst loadings corresponding to either 0.002 or 0.02 equivalents relative to the amine functional groups of TAPB. Representative catalyst masses included 0.67 mg and 6.7 mg $Sc(OTf)_3$, respectively. The monomer and catalyst solutions were individually sonicated until homogeneous, after which the catalyst solution was added to the monomer solution and vigorously stirred at room temperature for approximately 24 h to react. Following reaction completion, the resulting precipitate was collected by centrifugation at 10,000 rpm for 10 min. The isolated slurry was washed with dioxane/mesitylene (4:1 v/v) and recovered by vacuum filtration using Q5 filter paper (2–5 μm particle retention). The recovered COF slurry was subsequently dispersed in excess methanol (approximately 45 mL), sonicated for approximately 20 min, and isolated by vacuum filtration. The methanol-washed COF slurry was then dispersed in excess deionized water (approximately 45 mL), sonicated for approximately 20 min, and collected again by vacuum filtration. The final product was dried by rotary evaporation at approximately 40 °C for approximately 1 h to obtain the rosette-structured TAPB–PDA COF material.

## 1.3 Synthesis of Globular-Structured TAPB-PDA COF

Globular-structured TAPB-PDA COF materials were synthesized using acetic acid as the reaction catalyst. In a representative synthesis, TAPB (0.23 mmol) and PDA (0.34 mmol) were dissolved in 4.6 mL dioxane/mesitylene solvent mixture (4:1 v/v) under nitrogen protection. The catalyst solution was prepared separately by combining 1 mL of 10.5 M aqueous acetic acid with 4.6 mL dioxane/mesitylene solvent mixture, corresponding to approximately 15 equivalents of acetic acid relative to the amine functional groups of TAPB. The monomer solution and catalyst solution were sonicated individually, after which the catalyst solution was added to the monomer solution and vigorously stirred at room temperature for approximately 24 h to react. Following reaction completion, the resulting precipitate was isolated and processed according to the same centrifugation, washing, filtration, solvent-exchange, and drying procedures described above for the rosette-structured TAPB-PDA COF.

## 1.4. Electrode fabrication and cell assembly

A slurry was prepared comprising active material, CNT, and CMC solution (5 wt.%) with a weight ratio of 60: 30: 10 (80: 10: 10, and 40: 50: 10 for different CNT content experiments). The slurry was blade coated (purchased from MTI) on a copper foil (MTI) and dried under 90 °C in a vacuum oven overnight. The active material mass loading was controlled around 0.5 - 1 $mg/cm^2$. For 4-point electronic conductivity measurements, the mass loading was controlled around ~ 2 $mg/cm^2$. The coated electrode was further cut into a 12 mm diameter small circle. CR2032 coin cells were assembled using polished Li metal as both the counter electrode and reference electrode, and polypropylene membrane as a separator (Celgard 2400) inside an argon filled glove box with moisture and oxygen content lower than 0.5 ppm. The assembled cells were stored overnight in air prior to measurement.

## 1.5 Electrochemical measurement

Constant current measurements were obtained using a WHW-25L+15C-5V100mA-16CH chamber purchased from Neware. Electrochemical Impedence Spectroscopy (EIS, 1 MHz to 0.1Hz) was performed using a PMC 200 purchased from AMETEK. *Ex situ* EIS measurements were performed using PMC 200 (AMETEK) from 0.1 MHz to 0.1 Hz. *In situ* EIS measurements were performed during cyclic voltammetry (CV) scanning over a voltage range of 0.01-3.0 V with 0.1 mV $s^{-1}$. EIS spectra were collected at 0.2 V intervals throughout the scan. Before each EIS measurement, the cell was held at the selected potential for 3 h to allow equilibration, followed by a 1 h rest period prior to impedance data acquisition. CV scanning (0.1 mV $s^{-1}$) and *b*-value test (0.1, 0.3, 0.5, 0.7, 1, 1.5, 2 mV $s^{-1}$) obtained using a MZTC Multi-Chamber purchased from Arbin. Galvanostatic intermittent titration technique (GITT) was measured with 50 mA $g^{-1}$ current density, 1-hour charge/discharge followed by a 3-hour rest between 0.01V to 3V. The DRT fitting was performed using the DRT tool; relevant references have been cited in the main text.

## 1.6 Instrumentation and characterization

A field emission scanning electron microscope (SEM) (Hitachi S-4300) was used for SEM measurements. All samples were sputter-coated (40 s) with Iridium before imaging to improve conductivity and image quality. Transmission electron microscope (TEM) was operated using a JEOL JEM2100. ATR-FT IR spectra were recorded on a Nicolet™ iS™ 10 FTIR spectrometer. Powder X-ray Diffraction (PXRD) patterns were collected at room temperature using a Panalytical Empyrean XRD at 45 kV and 20 mA. Materials Studio was used to compute theoretical diffraction patterns based on CIF files obtained from the Materials Cloud database[1] for TAPB-PDA in their eclipsed form. Nitrogen physisorption analysis was performed on a Micromeritics ASAP 2020 instrument under liquid nitrogen conditions (77 K). Prior to measurements, samples were degassed at 120 °C under 6 µmHg vacuum for 24 h. Measurements of adsorption and desorption branches were made according to a pressure table. Total surface areas were calculated by applying the Brunauer-Emmett-Teller (BET) method. Pore size distributions were obtained from the adsorption branch by applying the non-local density functional theory (NLDFT) method specifically with the $N_2$ – Cylindrical Pores – Oxide Surface model[2]. Proton-coupled F19 NMR experiments were run on a 400 MHz Bruker Ascend NMR. 500 µl solvent from the LH H-cell tank and 500 µl FEC were mixed. 100 µl mixture was mixed with 500 µl Dimethyl sufoxide-$d_6$ for NMR analysis.

For thermogravimetric analysis (TGA), TAPB-PDA globular and rosette were dried in vacuum oven (90 ℃) overnight. TGA was performed by heating the samples from room temperature to 100 °C at 10 °C $min^{-1}$, holding at 100 °C for 25 min, and then heating to 300 °C at 10 °C $min^{-1}$.For the salt removal experiment, TAPB-PDA globular and rosette (5 mg each) were thoroughly wetted with 3 mL of 1 M $LiPF_6$ in EC/DEC. Excess electrolyte was removed by filtration through a 0.45 μm polyvinylidene fluoride (PVDF) membrane. Each sample was then washed three times with DEC (3 mL per wash) and dried overnight under vacuum at room temperature in a glovebox.

Raman spectra were obtained using a Horiba LabRAM HR Evolution spectrometer with a 633 nm visible laser excitation. This laser was focused through a confocal microscope with an x50 objective (Olympus LMPLFLN50X) with power at the sample of 8.5 mW to avoid photothermal effects and sample degradation. The Raman spectra were calibrated using a silicon standard with a reference peak of 520.7 $cm^{-1}$. The spectral region between 600 and 1799 $cm^{-1}$ was used for this experiment. All spectra were collected using LabSpec 6 software and the Gaussian fitting was operated by Origin 2026 software.

XPS spectra were acquired with a custom built Specs XPS system equipped with a monochromated XR50MF Al Kα x-ray source which produced a beam of 1486.6 eV photons. Electrons were detected with a Phoibos 1D-DLD hemispherical analyzer with an acceptance angle of 44° and a mean analyzer radius of 150 mm. The angle between the x-ray source and detector was fixed at 54.7°.

Samples were mounted to a stainless steel sample plate using carbon tape. Charge neutralization of the sample surface was performed using a beam of 2eV electrons at a current of 20μA. In order to quantify the composition of the electrodes below the surface layer, a 5 keV $Ar^+$ beam was used to sputter away material. The sputter rate was calibrated by sputtering through $Al_2O_3$ films of known thicknesses and was not corrected for the composition of the electrodes.

Survey spectra were acquired at a pass energy of 100 eV and core level spectra were acquired at a pass energy of 20 eV. The spectra were quantified by subtracting a Shirley-type background from each peak and normalizing the peak area by its Scofield sensitivity factor and the inelastic mean free path of the photoelectrons using the TPP-2M approximation. The binding energy of the peaks was corrected by fixing the C1s peak from $CO_3$ bonding, since this was a consistently prominent and well isolated peak in each data set. XPS spectra were fitted using XPSPEAK 41.

## 1.7 Finite-element diffusion simulations

Three-dimensional diffusion models of a single rosette flake and a globular core were constructed in COMSOL Multiphysics 6.3 by combining TEM-derived outlines with an idealized AA-stacked pore lattice. The flake dimensions were based on SEM and TEM observations, spanning 100 nm along the in-layer x direction and 85.687 nm along the stacking direction, z, with the outline extruded by 20 nm along y. The globular envelope retained the experimentally observed shape and was generated by revolving the mean left and right outline radii about a fixed z axis, with a local contour correction. Hexagonal pores had a flat-to-flat width of 3.0 nm and a lattice pitch of 3.7 nm. Molecular layers were assigned a thickness of 0.34 nm and a repeat spacing of 0.35 nm.[1] Interlayer gaps contributed neither dry mass nor liquid transport pathways. Dry framework volume was calculated by integrating the envelope area minus pore area over occupied layer intervals, including truncated terminal layers. To match the COF-mass basis used for electrode comparisons, the globular geometry was scaled to the same dry framework mass as the flake, yielding dimensions of 61.639 × 61.639 × 63.519 nm at a common framework density. The flake and globular geometries intersected 245 and 183 molecular layers, respectively. These layers defined the mass calculation and were not discretized as separate atomistic domains.

All flake pores were explicit, whereas the globular model combined explicit peripheral pores with an anisotropic homogenized core. The core pore-volume fraction, $\varphi$, weighted storage and axial transport, giving the transport tensor $\mathrm{diag}(0, 0, \varphi D_p)$ in the pore-aligned frame. Transient Fickian diffusion was solved with a coefficient-form partial differential equation, quadratic finite elements, and adaptive backward differentiation formula time stepping. Simulations covered 0-2 ms with prescribed diffusivities of $D_p = 1.6 \times 10^{-12}$ $m^2$ $s^{-1}$ and $D_b = 1.3 \times 10^{-10}$ $m^2$ $s^{-1}$.[1,2] The solvent-filled pores were initially solute-free, whereas the external liquid was initially at $c_{out}$ = 1 M, which was maintained at the outer boundary of a common reservoir domain. Concentration and normal flux were continuous across liquid interfaces, and framework walls were impermeable, restricting entry into the framework to pore-channel openings. Transport was driven solely by the concentration gradient, without convection, electromigration, adsorption, or electrochemical reactions. Filling was quantified as $F(t) = N(t)/(c_{out}Vp)$, where N included porosity-weighted core inventory and Vp was each geometry’s accessible pore volume. The times t50 and t90 were interpolated from F(t) at 0.5 and 0.9, respectively.

## 1.8 DFT

Density functional theory (DFT) calculations were performed with the Vienna Ab initio Simulation Package (VASP)[3]. Geometric relaxations of the pristine and intercalated COF models employed the generalized gradient approximation (GGA) with the Perdew–Burke–Ernzerhof (PBE) exchange–correlation functional[4]. The electronic structures of TAPB-PDA, 1Li@TAPB-PDA, and 2Li@TAPB-PDA were subsequently evaluated with the Heyd–Scuseria–Ernzerhof (HSE06) hybrid functional[5, 6]. The Brillouin zone was sampled using a $1 \times 1 \times 5$ Monkhorst–Pack k-point mesh [7] for all models. Structures were considered relaxed when the residual force on every atom fell below $10^{-5}$ eV $Å^{-1}$, and a plane-wave kinetic energy cutoff of 550 eV was applied throughout. The lattice vectors were permitted to relax in all directions, ensuring that each system reached its equilibrium geometry.

The initial structure of the pristine TAPB-PDA COF was obtained from the CoRE COF Database[8]. After relaxation, the optimized lattice parameters are a = 37.00 Å, b = 37.31 Å, c = 3.83 Å, $\alpha$ = 70.85°, $\beta$ = 91.57°, and $\gamma$ = 120.01°. Whereas $\alpha = \beta$ = 90.00° in an ideal eclipsed stacking, the layers undergo a slight lateral displacement during geometry optimization, consistent with the offset stacking motifs that are commonly considered alongside eclipsed stacking in layered COFs[9]. We attribute this displacement to relief of interlayer electrostatic repulsion. Despite this displacement, the interlayer distance remains 3.48 Å. The optimized unit cell was expanded to two layers to provide unoccupied interlayer space for intercalation, and no vacuum was imposed in any direction. Defect sites were modeled by removing a single PDA linker and terminating the resulting undercoordinated N atoms with H.

## 1.9 Intercalation Energies

Due to the variety of available binding sites (imine, linker-benzene, and node-benzene) and their differing affinities, Li does not necessarily fill one site type completely before occupying another. To account for this, we aim to calculate the differential intercalation free energy of Li intercalation progressively with increasing Li loading. The reduction reaction during uptake of $Li^+$ is given by: $Li^+ + e^- + COF \rightarrow Li - COF$. The free energy of intercalation, $\Delta G_{intercalation}$ is given by

$$\Delta G_{intercalation} = G_{Li-COF} - G_{COF} - \mu_{(Li^+ + e^-)} \quad \text{Equation S1}$$

where the three terms on the right hand side are the free energies of Li-intercalated COF, the pristine COF, and the Li-ion and electron pair. Assuming the reference is a standard lithium electrode (SLE), we can write,

$$\mu_{Li^+ + e^-} = G_{Li} - |e|U_{SLE} \quad \text{Equation S2}$$

Where $G_{Li}$ is the free energy of Li bulk (body centered cubic crystal), and $U_{SLE}$ is the applied potential with respect to the standard lithium electrode. As a first approximation, given that these electrochemical studies are at room temperature, we assume that the free energy changes are not dependent on temperature- or entropy-driven corrections; therefore, we can approximate the free energy changes to that of DFT energy changes. Thus, we write

$$\Delta G_{intercalation} = E_{Li-COF} - E_{COF} - E_{Li} + |e|U_{SLE} \quad \text{Equation S3}$$

where the energy terms on the right hand side are the DFT energies of Li-intercalated COF, pristine COF, and that of Li in bulk (energy per Li).

We consider stepwise addition of Li into COF to progressively occupy various sites in the pore. In this case, we compute the differential intercalation energy of adding a Li atom to a COF containing n-1 Li atoms already intercalated. Specifically,

$$\Delta E_{intercalation} = E_{(n)Li@COF} - E_{(n-1)Li@COF} - E_{Li} + |e|U_{SLE} \quad \text{Equation S4}$$

where $E_{(i)Li@COF}$ is the energy of COF with $i$ Li atoms intercalated.

## 1.10 Electronic Structure and Bader Charge

The electronic properties of the TAPB-PDA framework were evaluated using Density of States (DOS), Bader charge analysis, and charge difference isosurfaces to characterize charge transfer mechanisms during initial lithiation. The pristine COF is a semiconductor with a calculated bandgap of 1.2 eV. The valence band maximum (-0.8 to -0.2 eV) is dominated by carbon states, with nitrogen contributions localized deeper near −1.4 eV. The conduction band minimum is similarly carbon-dominated, though nitrogen contributes a proportionally high projected weight (roughly 25-33%) relative to the 12:1 framework C:N ratio. Upon the intercalation of a single Li atom (1Li@TAPB-PDA), the valence band shifts by approximately 1.2 eV relative to the Fermi level, introducing new occupied states near the Fermi level. The energy range, width, and C:N weight ratio of these states match the lowest conduction band of the pristine framework, indicating that initial intercalation acts as a n-type dopant wherein the Li electron populates the framework's C/N $\pi^*$ conduction orbitals. The Li-projected DOS confirms this, localizing nearly all weight into the unoccupied states (1.5 to 8 eV, peaking near 5.5 eV) with a negligible contribution to the filled gap-edge states. Bader charge analysis assigns the intercalated Li a charge of +0.9e, confirming it is ionized with its electron delocalized across the framework. This charge transfer is visualized in the charge difference isosurface, which concurrently details charge depletion near the C–N bond.

The intercalation of a second Li atom (2Li@TAPB-PDA) yields a structurally symmetric but electronically analogous profile. The valence band edge remains near −1.1 eV, and the populated C/N band persists at the Fermi level, extending to slightly lower energies while the Li-projected weight remains negligible. Between the 1Li and 2Li states, the band edges shift by only 0.2 eV. This minor displacement, compared to the 1.2 eV shift during the first intercalation step, occurs because the second electron enters a conduction band that already possesses a high density of states (~4 states/eV). Charge accumulation in the 2Li framework mirrors the 1Li state but is more extensive. The second Li atom donates an equivalent 0.90 $e$; however, the geometric symmetry of the 2Li configuration induces a slight supplementary charge transfer to the nodal benzene rings. The primary site of charge accumulation remains the coordinated imine nitrogen, which gains approximately 0.11 $e$, consistent with the transfer magnitude observed in the single-lithium state.

# 2. Supporting figures and tables

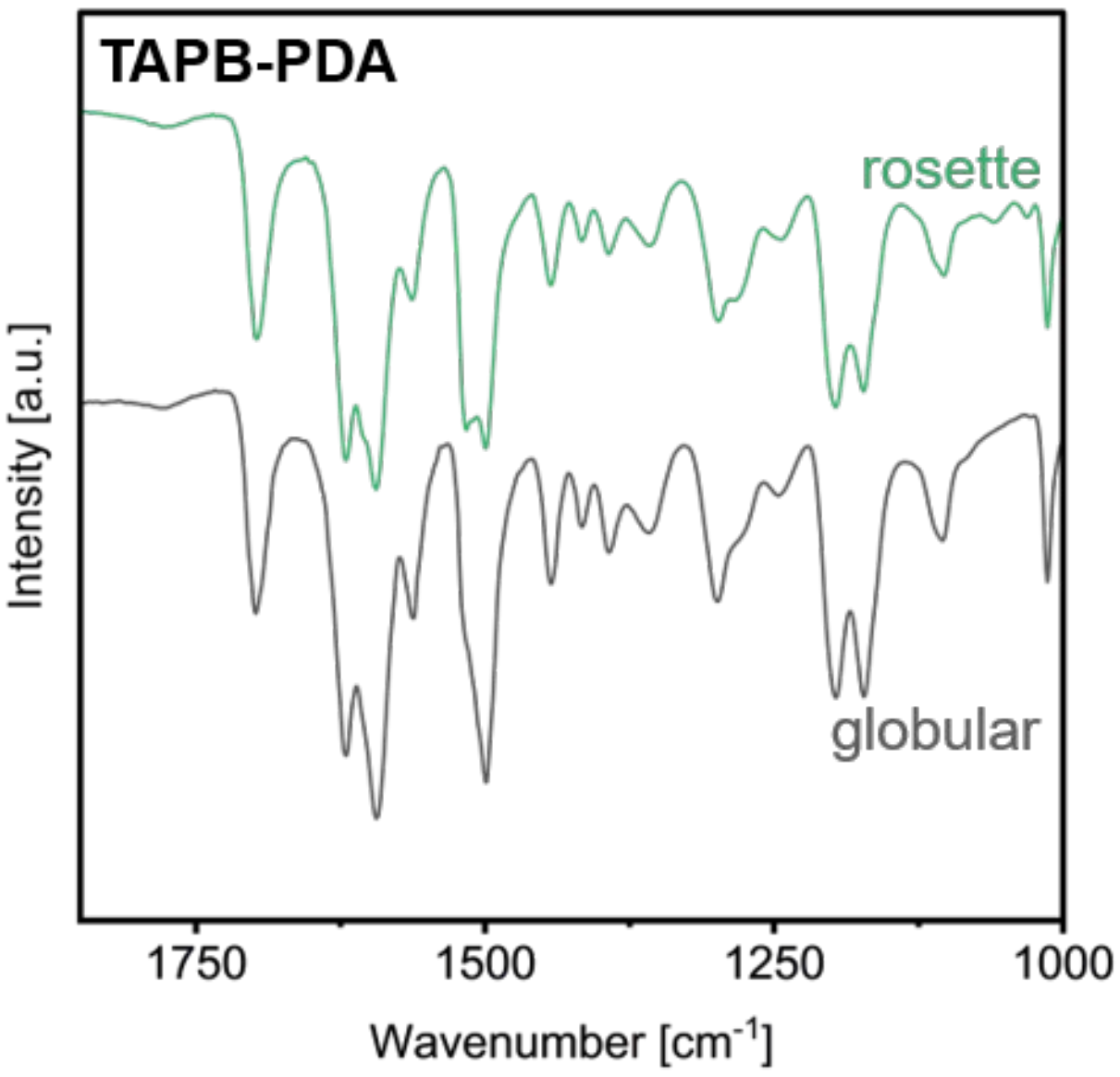

Figure S1. FTIR for TAPB-PDA globular and rosette COF.

Table S1. Calculated vibrational frequencies (in $cm^{-1}$) and mode assignments for the pristine TAPB-PDA COF

| Number | Vibrational mode | Vibrational Frequency (cm-1) |
| --- | --- | --- |
| 1 | C=N | 1621 |
| 2 | C=C | 1587 |
| 3 | Benzene ring deformation | 1412 |
| 4 | aromatic C-H | 1175 |

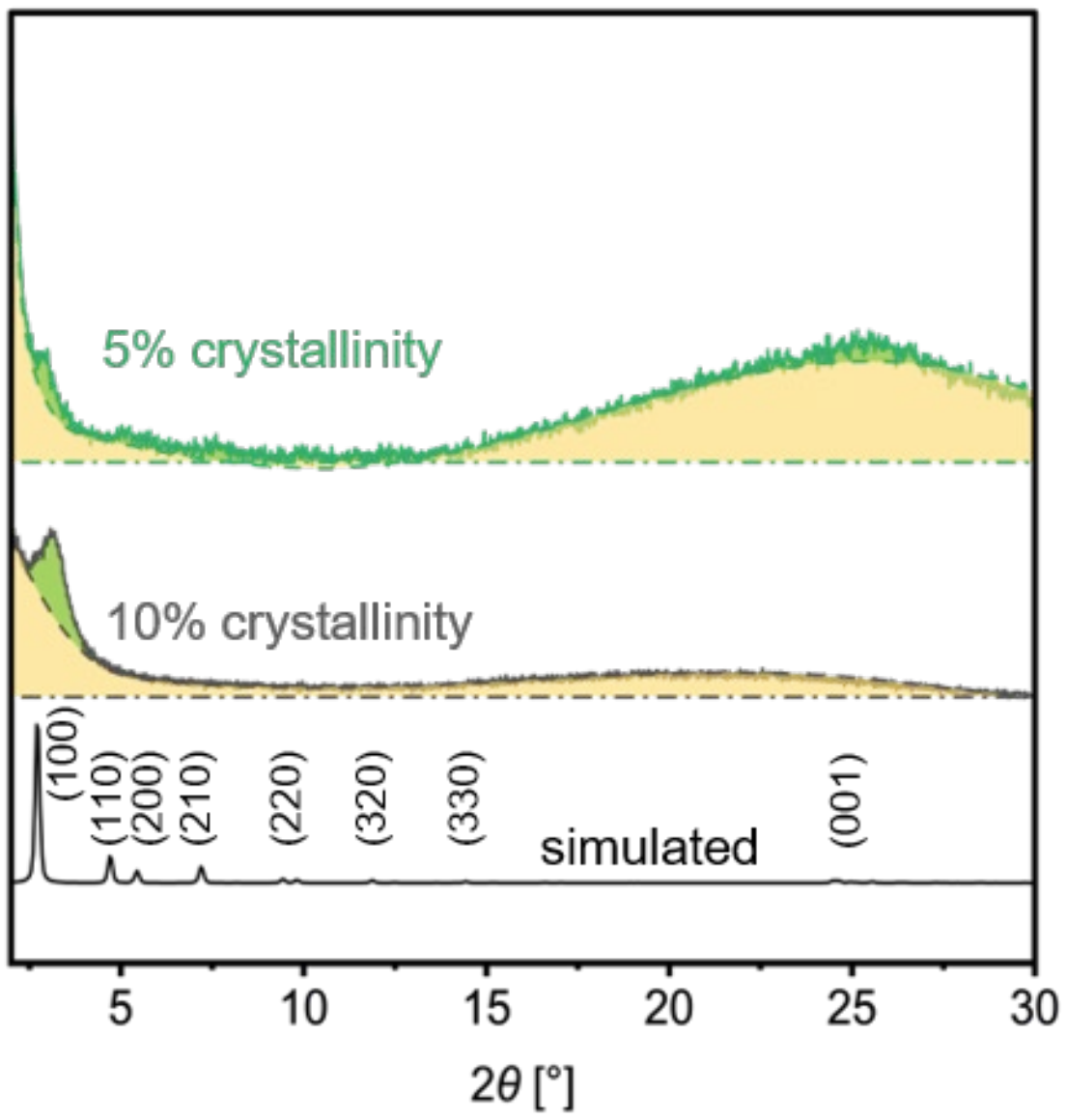

Figure S2. PXRD for TAPB-PDA globular (brown; ~10% crystallinity) and rosette (green; ~5% crystallinity) COF.

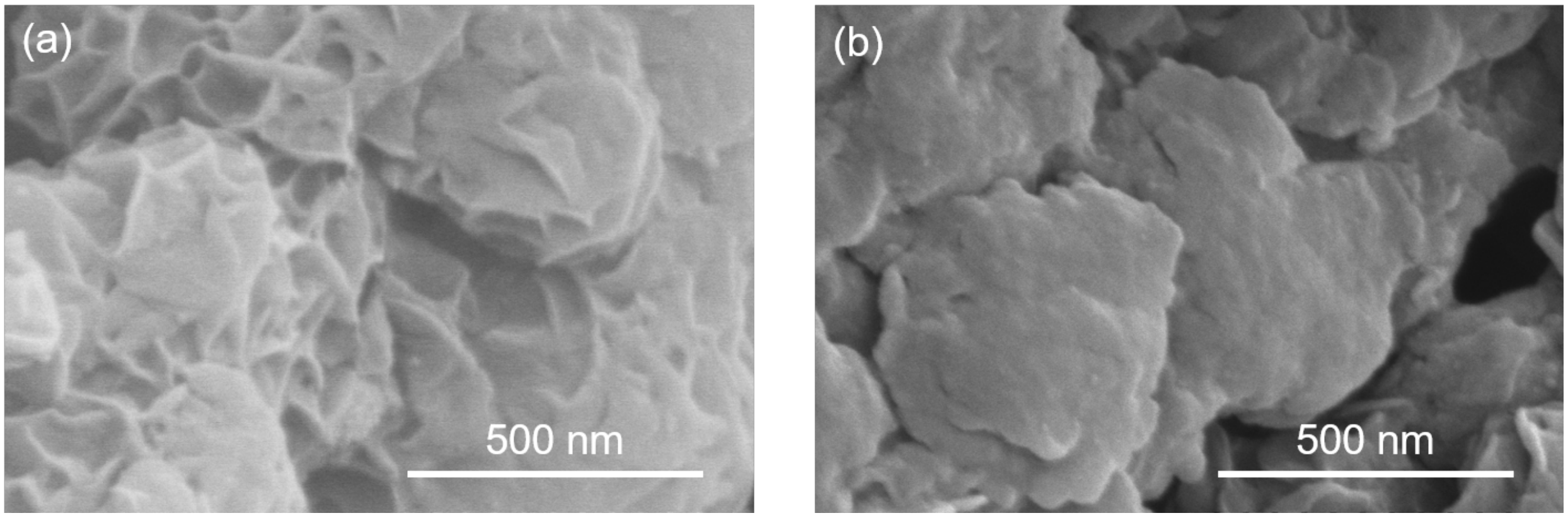

Figure S3. SEM images for (a) TAPB-PDA rosette and (b) globular COF after ball milling with CMC binder.

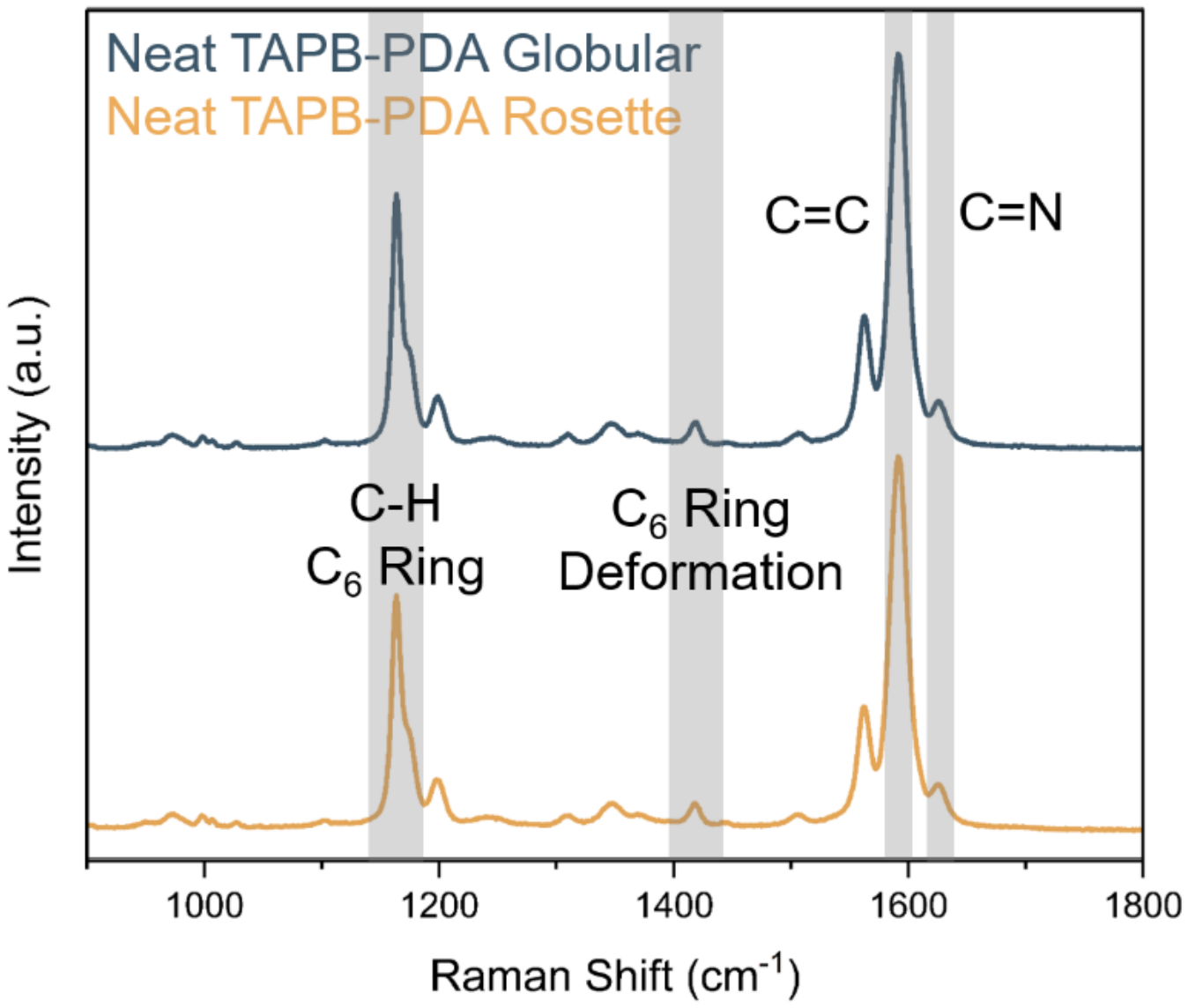

Figure S4. Raman spectrum for neat TAPB-PDA globular and rosette COFs.

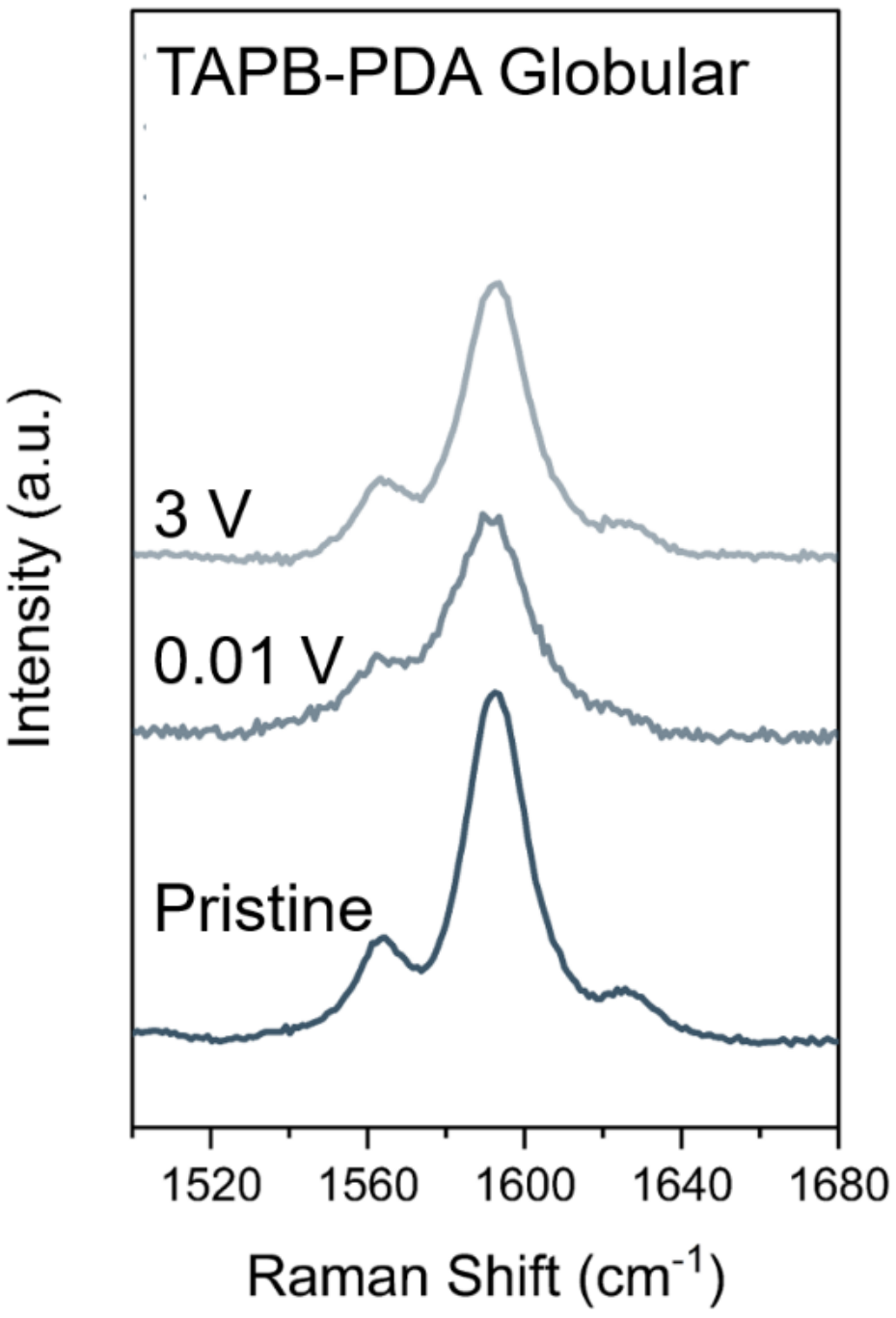

Figure S5. Raman spectrum for CMC bounded TAPB-PDA globular and rosette COFs.

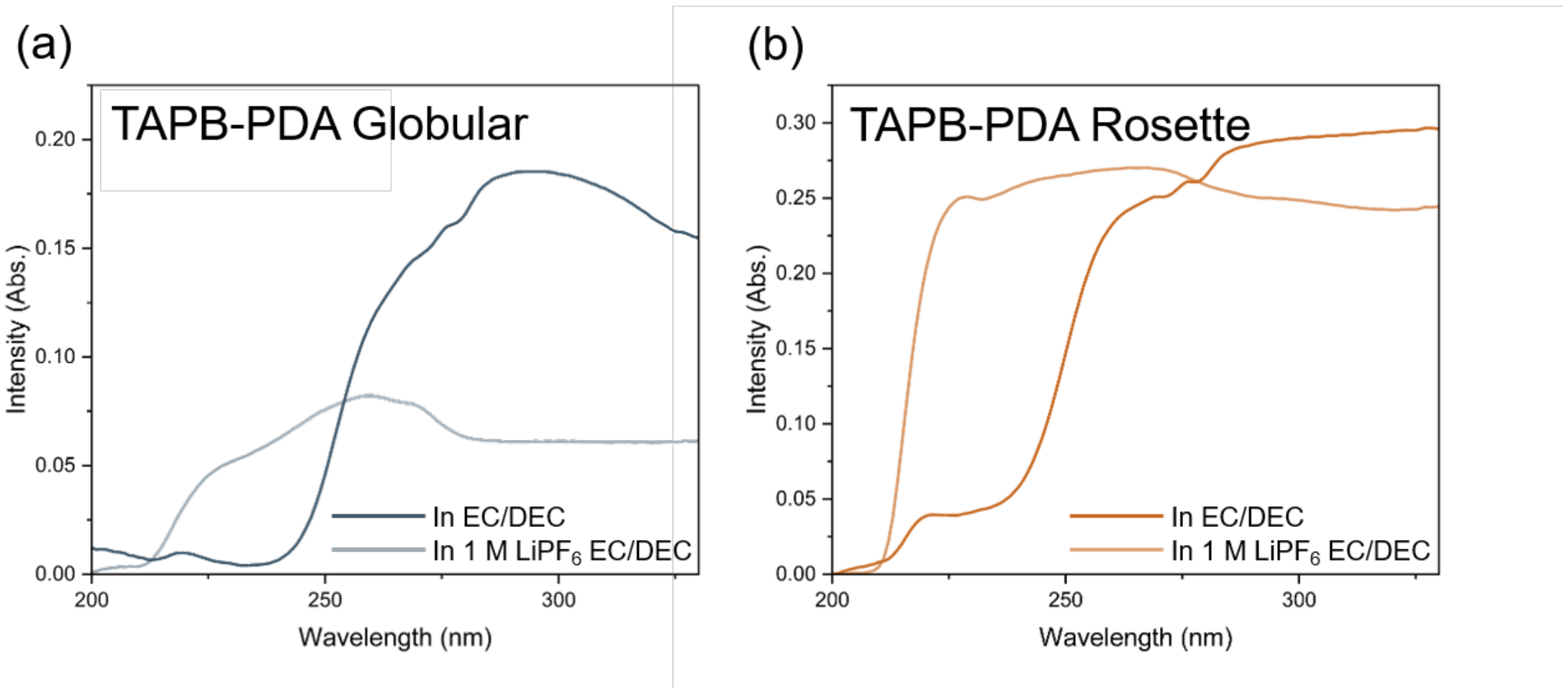

Figure S6. UV-vis spectrum for TAPB-PDA (a) globular and (b) rosette COFs in EC/DEC or 1 M $LiFP_6$ EC/DEC.

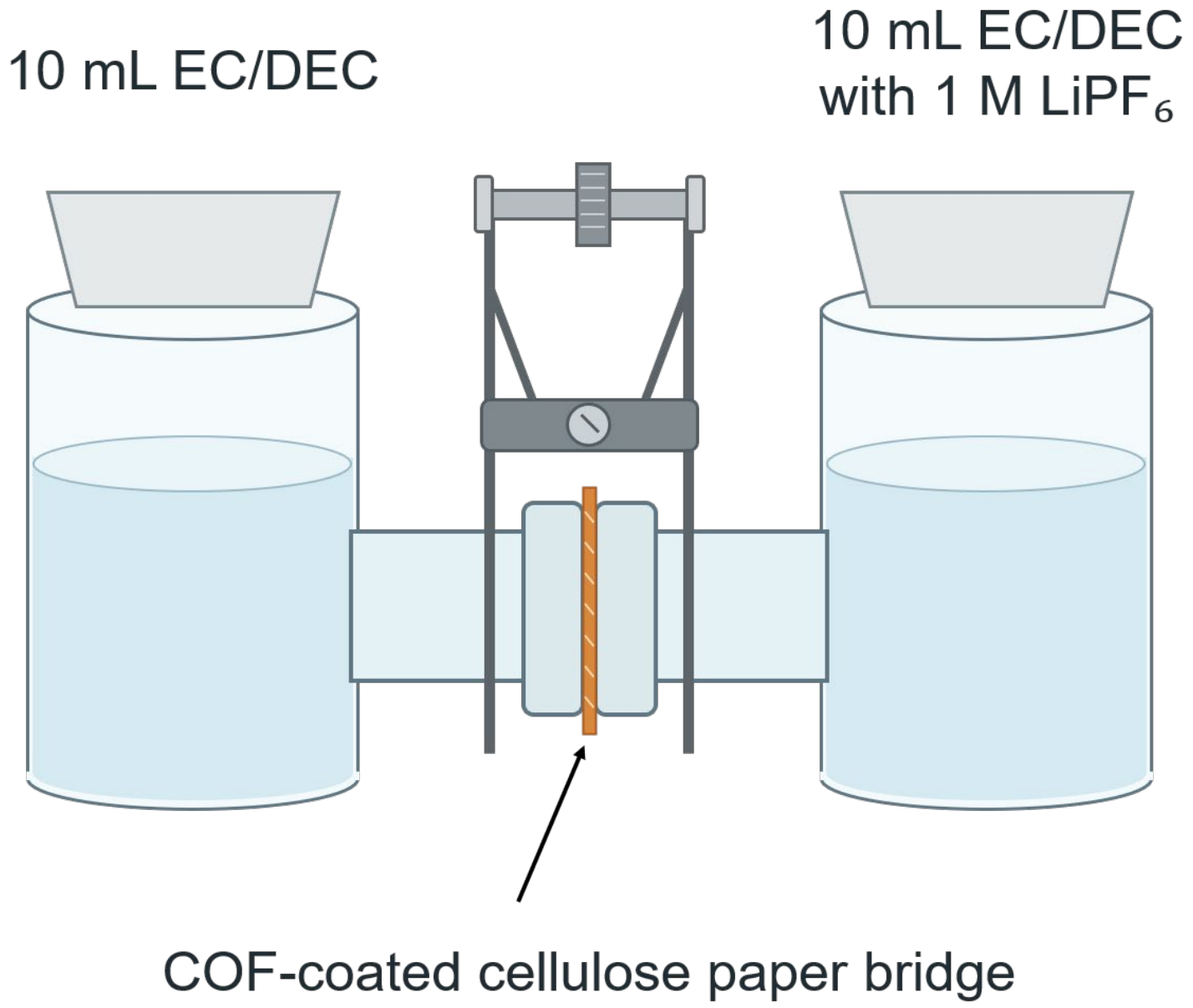

Figure S7. H-cell ion diffusion experiment set up.

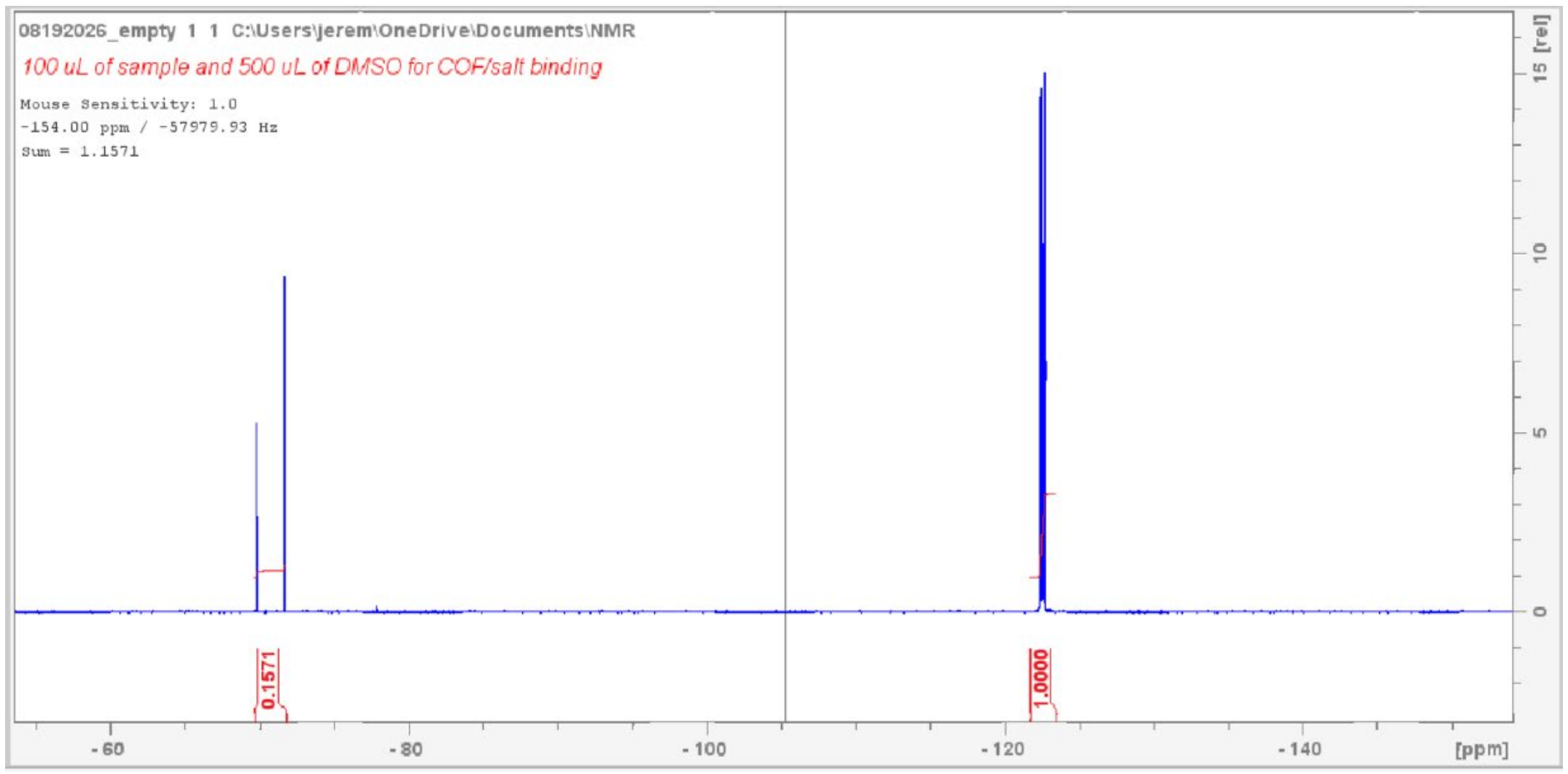

Figure S8. NMR $^{19}F$ spectrum for H-cell LH tank solvent after 3 h using cellulose paper as the bridge and FEC as the standard bar.

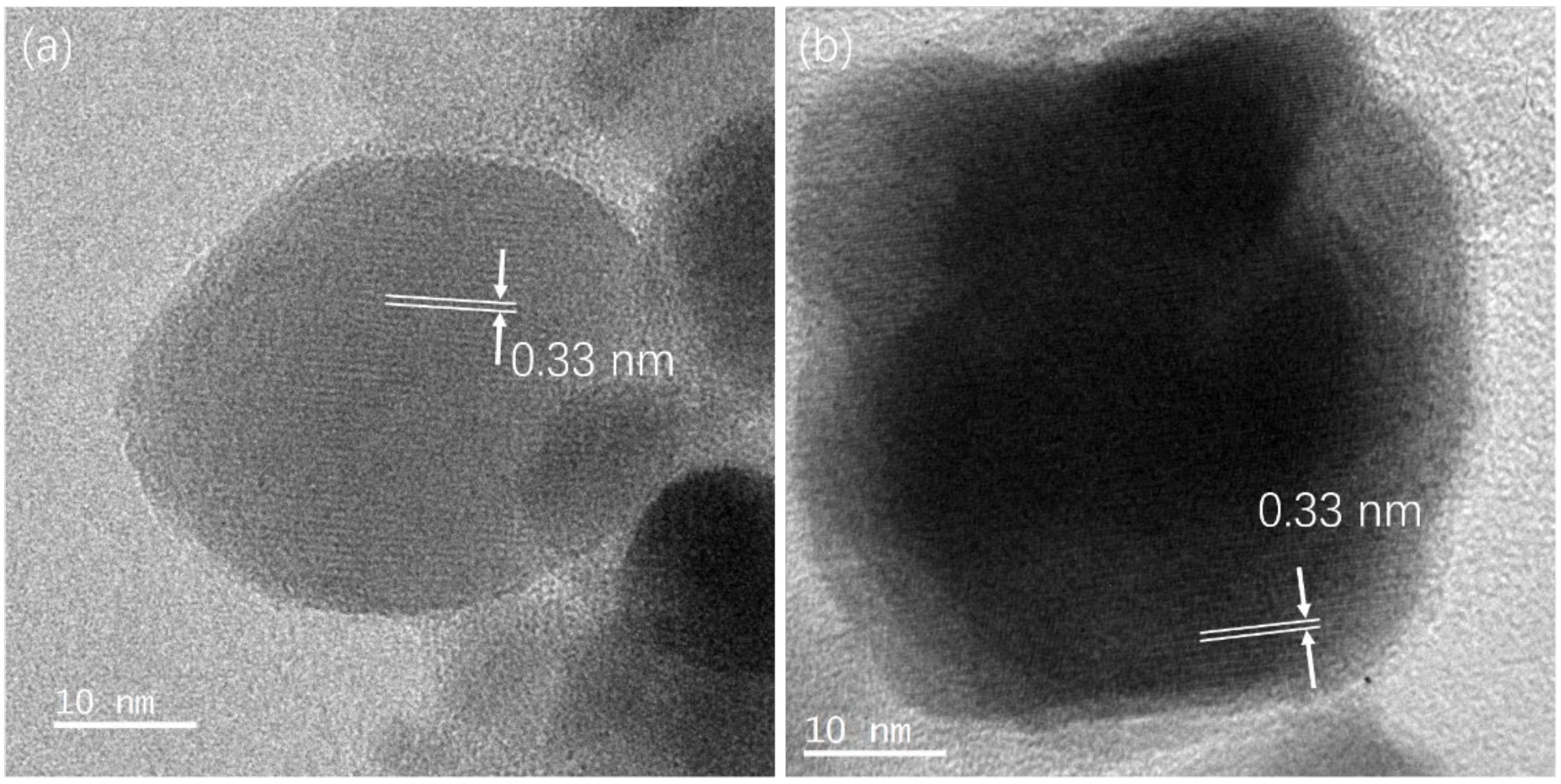

Figure S9. TEM images for (a) a single flake from TAPB-PDA rosette COF, and (b) the core of TAPB-PDA globular COF.

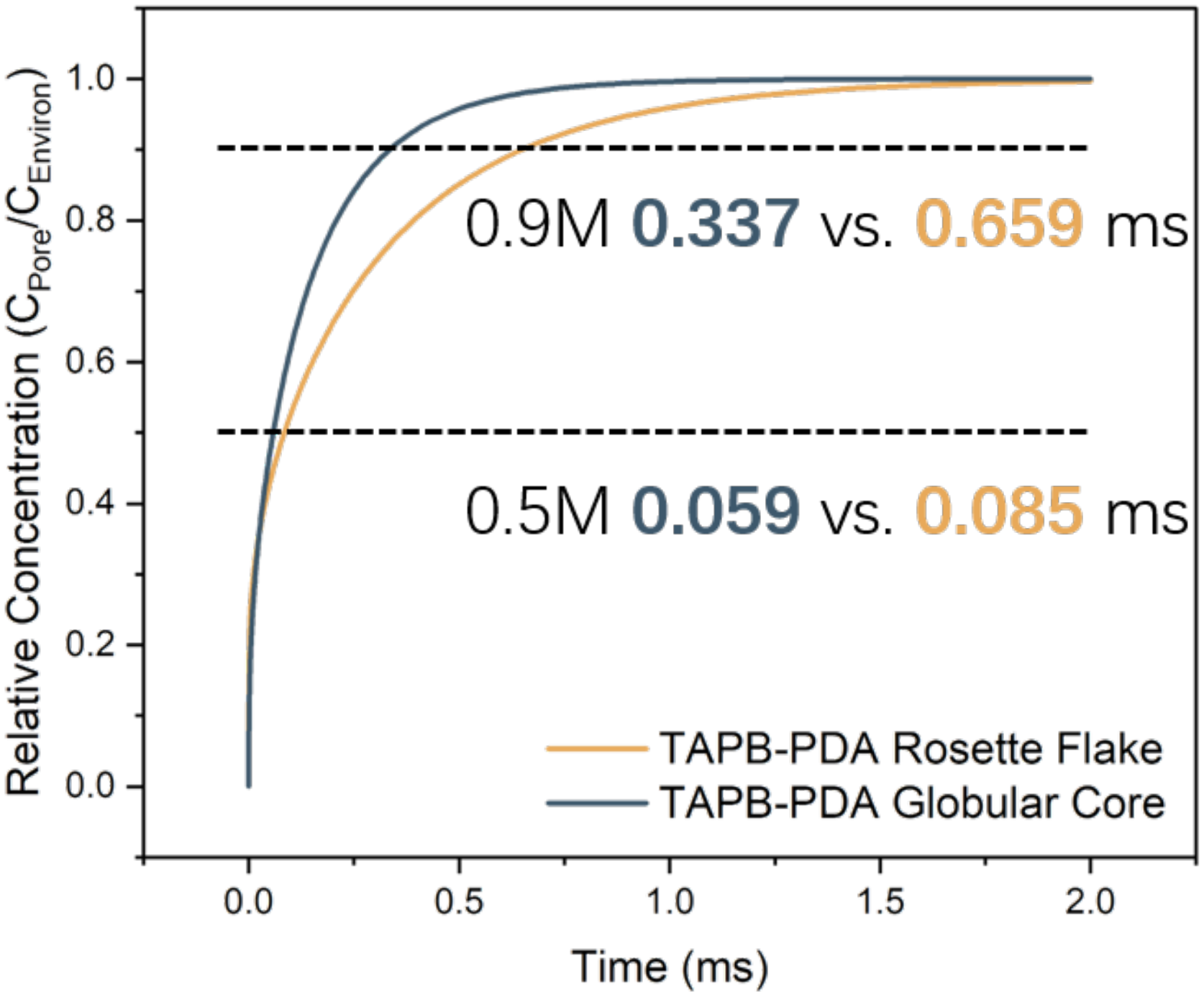

Figure S10. Simulated normalized pore-liquid inventories, F(t), for TAPB-PDA rosette flake and globular core particle with equal dry COF mass.

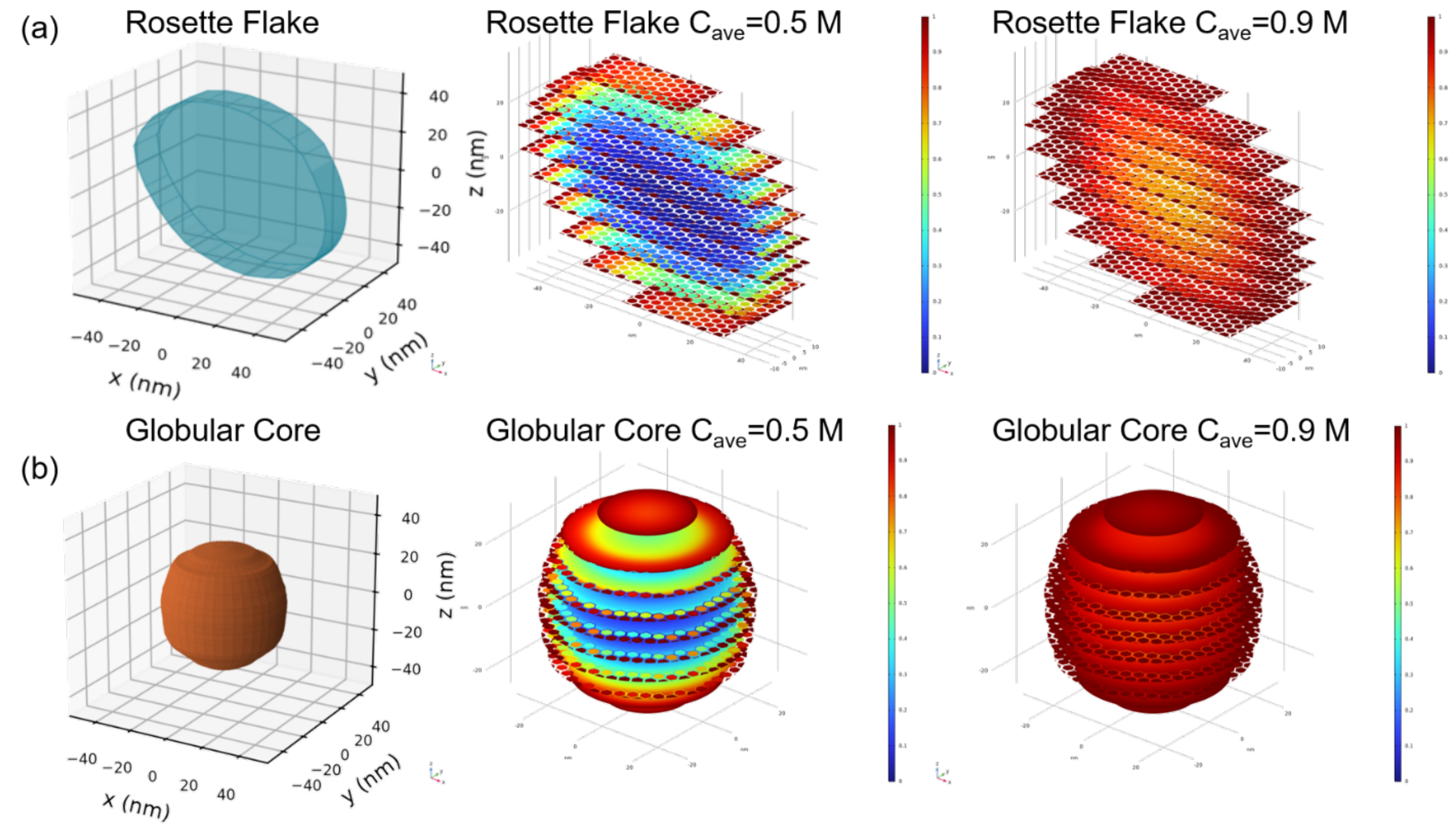

Figure S11. Spatial distribution of ion concentrations calculated using COMSOL.

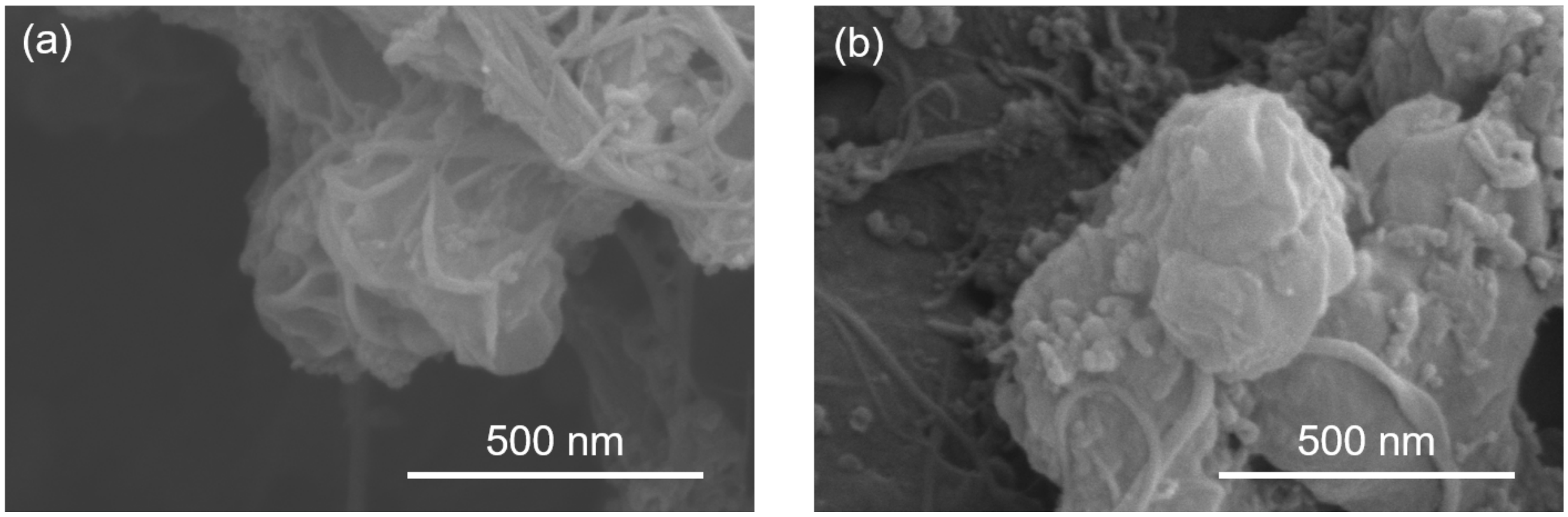

Figure S12. SEM images for (a) TAPB-PDA rosette and (b) globular COF after ball milling with CNT and CMC.

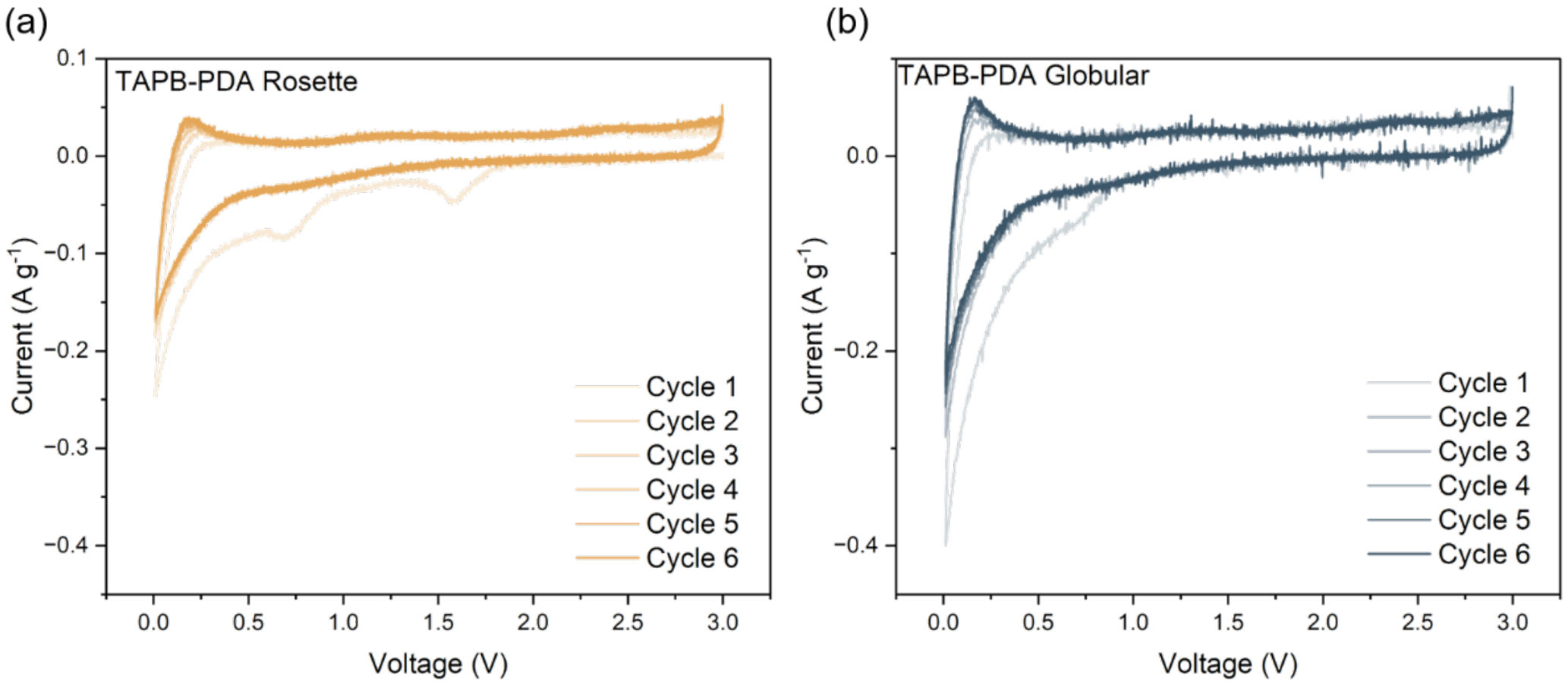

Figure S13. CV curves for TAPB-PDA (a) rosette and (b) globular COF electrodes from the first to the sixth cycles.

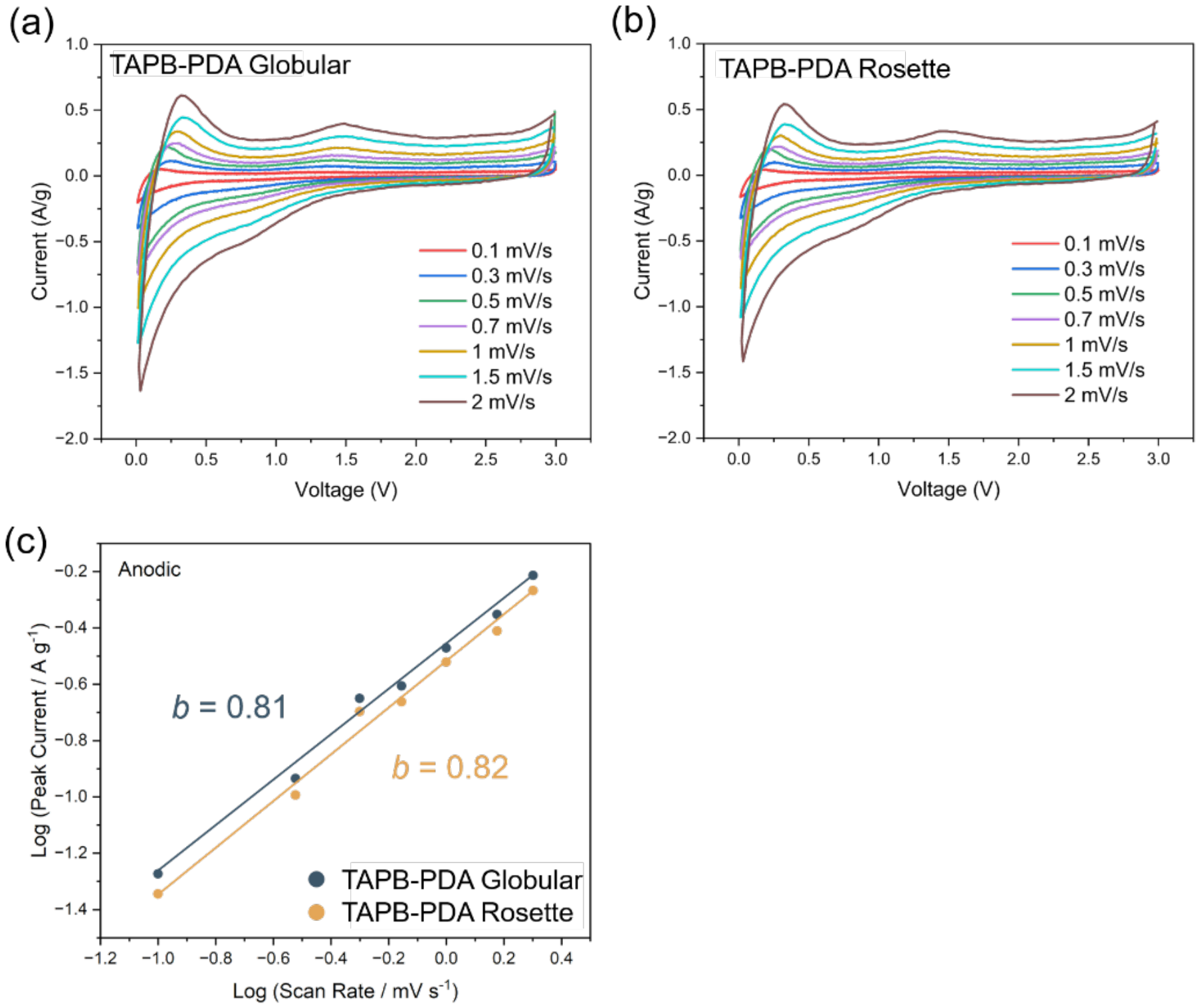

Figure S14. CV curves with different scanning rates for (a) TAPB-PDA globular and (b) TAPB-PDA rosette electrodes. And (c) the corresponding anodic peak $b$-value.

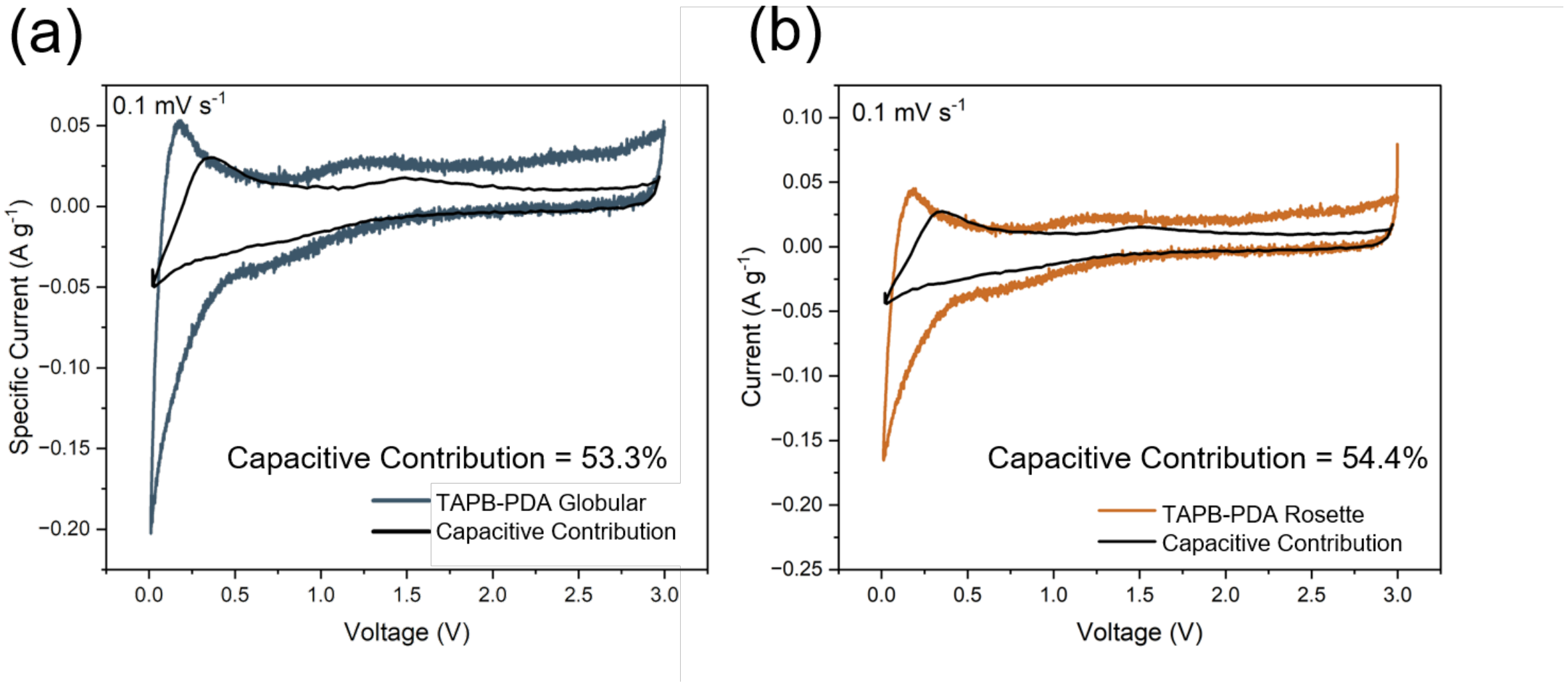

Figure S15. Capacitive contribution for (a) TAPB-PDA globular and (b) TAPB-PDA rosette electrodes at 0.1 mV $s^{-1}$ scanning rate.

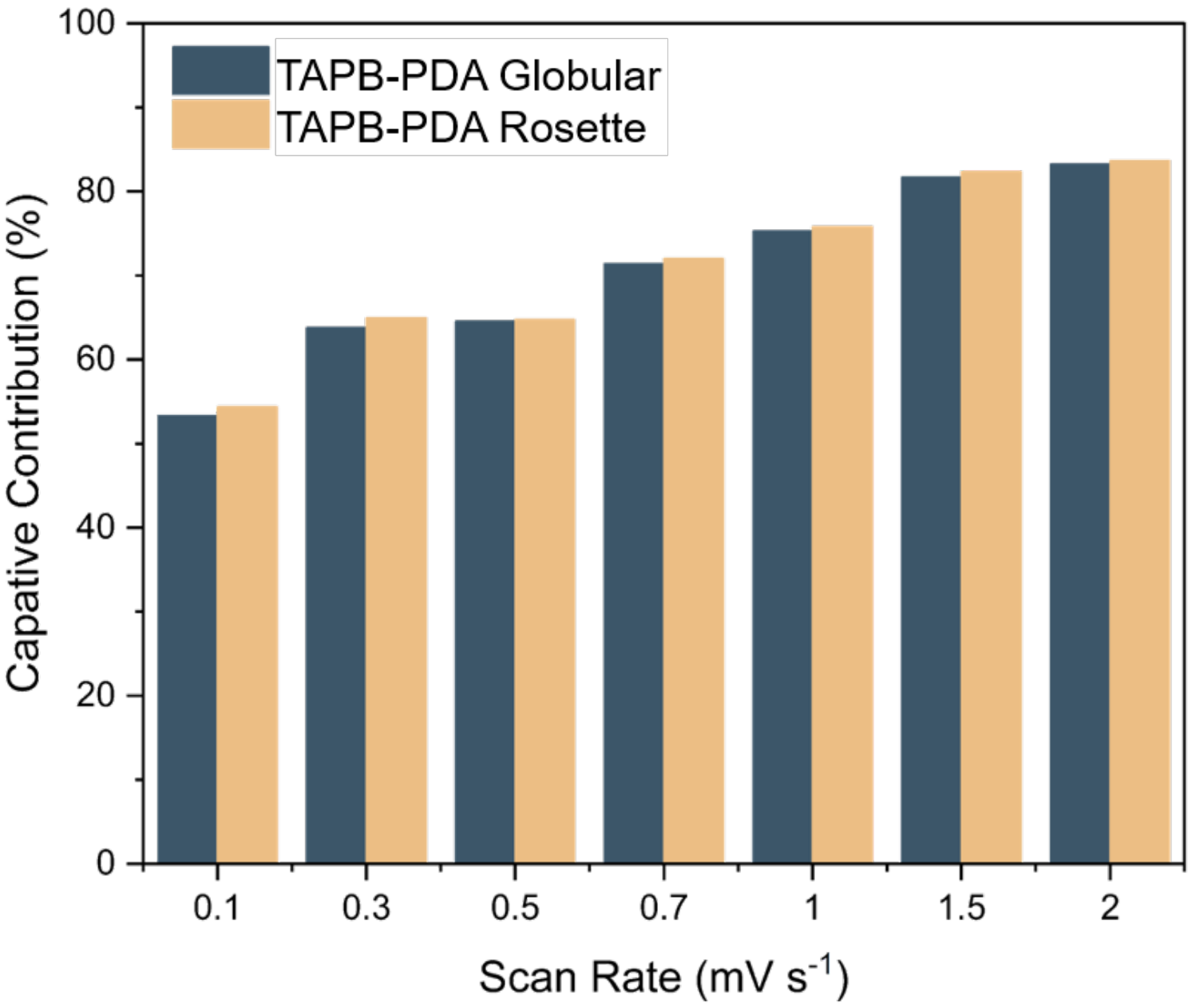

Figure S16. Capacitive contribution for TAPB-PDA globular and rosette electrodes at different scanning rates.

Table S2. Capacitive contribution for TAPB-PDA globular and rosette electrodes at different scanning rates.

| Scanning Rate ($mV\ s^{-1}$) | 0.1 | 0.3 | 0.5 | 0.7 | 1 | 1.5 | 2 |
| --- | --- | --- | --- | --- | --- | --- | --- |
| Capacitive Contribution Globular | 53.3 | 63.8 | 64.5 | 71.4 | 75.3 | 81.7 | 83.3 |
| Capacitive Contribution Rosette | 54.4 | 65.0 | 64.8 | 72.0 | 75.8 | 82.4 | 83.7 |

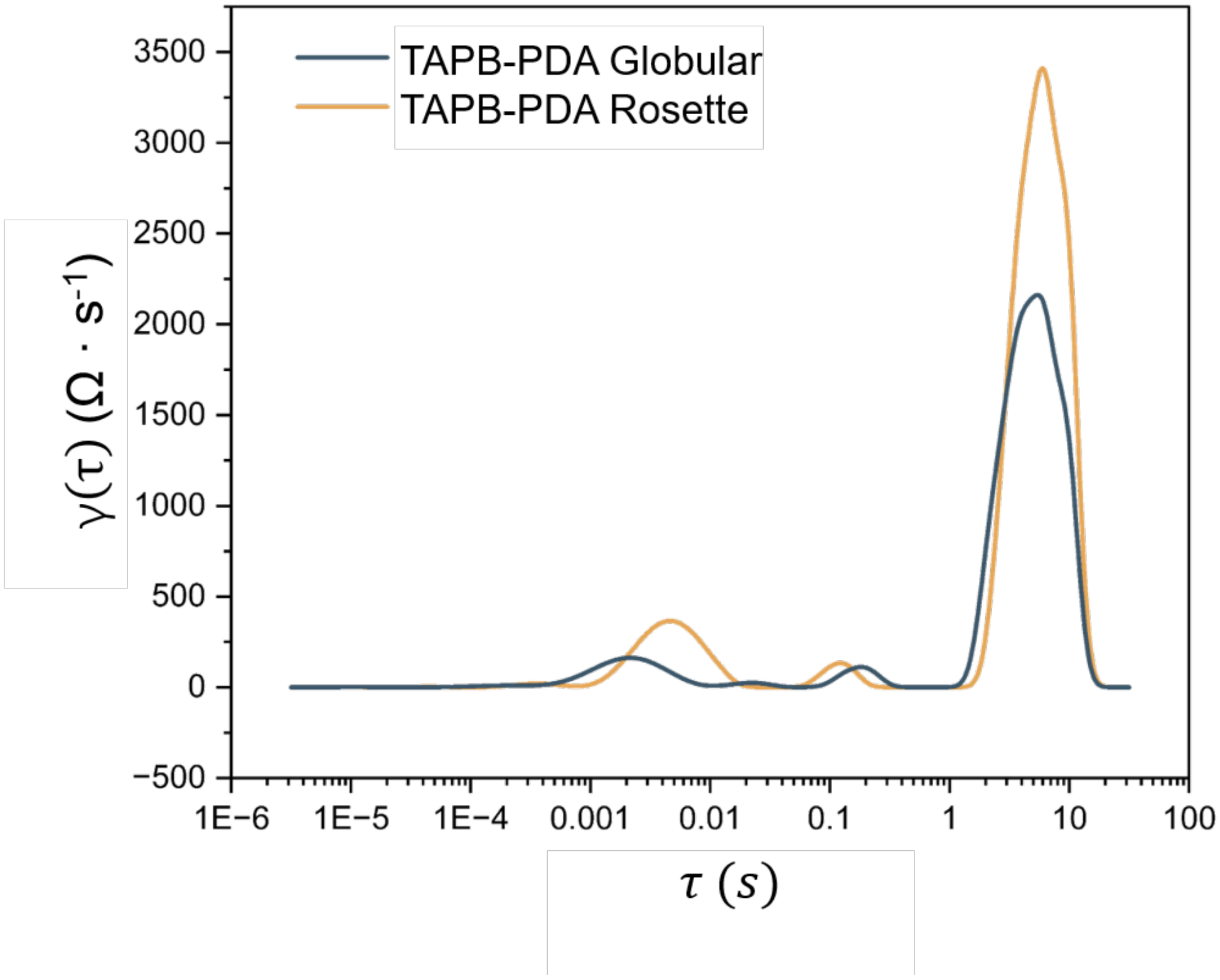

Figure S17. DRT spectrum for TAPB-PDA Globular and rosette electrodes derived from the EIS spectrum displayed in Figure 3b.

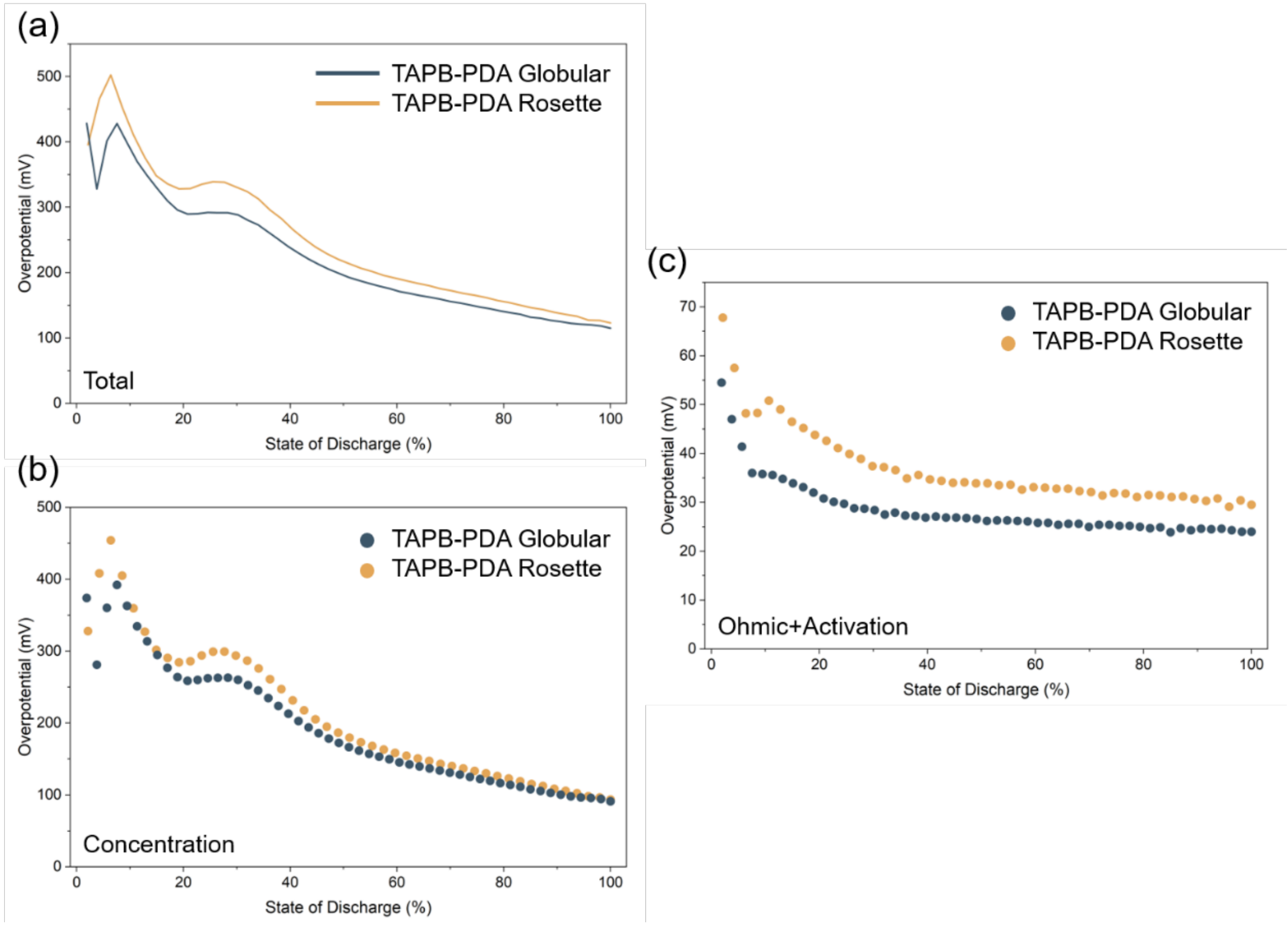

Figure S18. GITT-derived overpotential profiles of TAPB-PDA Globular and TAPB-PDA Rosette as a function of state of discharge: (a) total overpotential, (b) slow relaxation contribution, and (c) fast relaxation contribution.

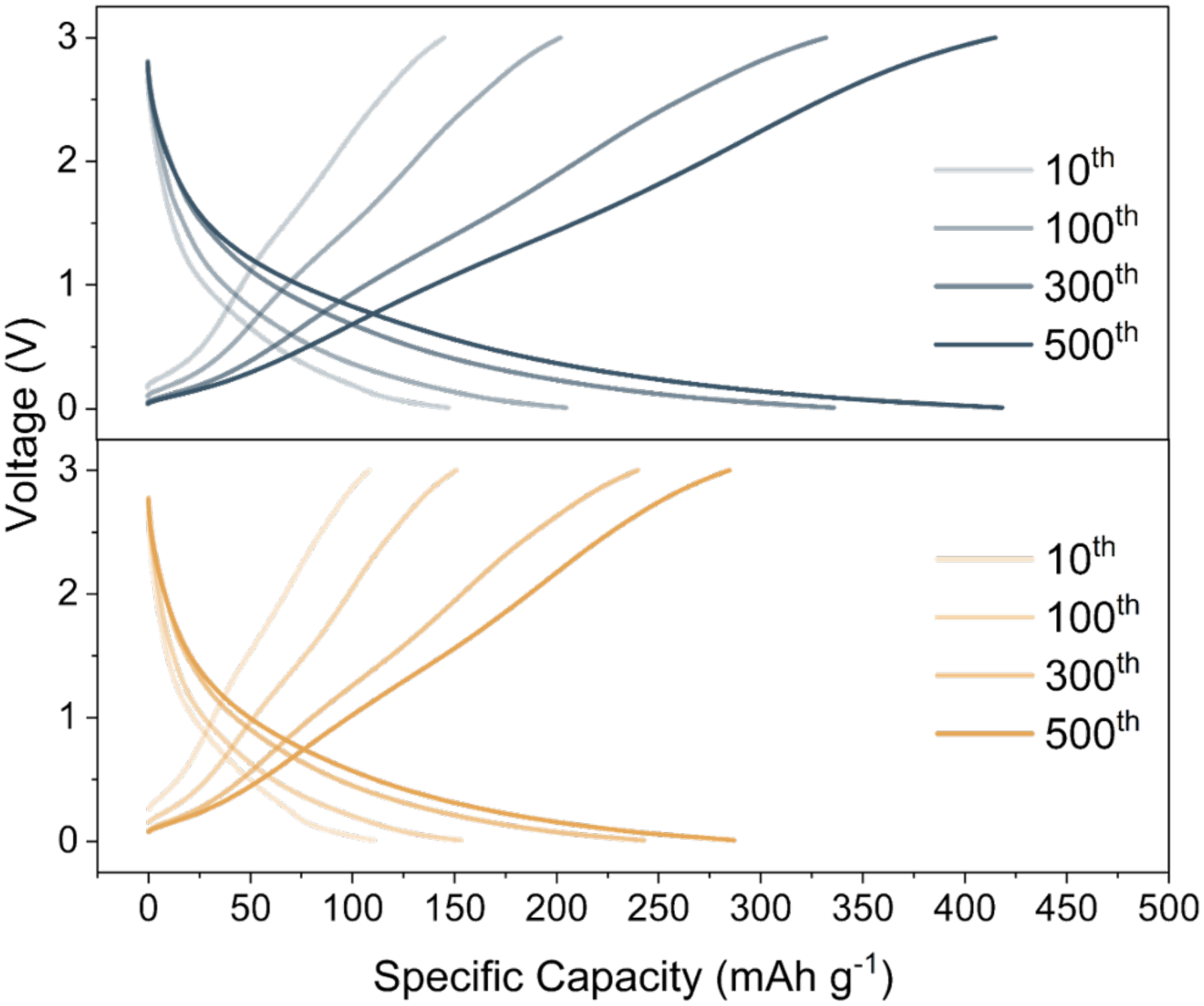

Figure S19. Charge and discharge curve for TAPB-PDA globular electrode (Top), and TAPB-PDA rosette electrode (Bottom).

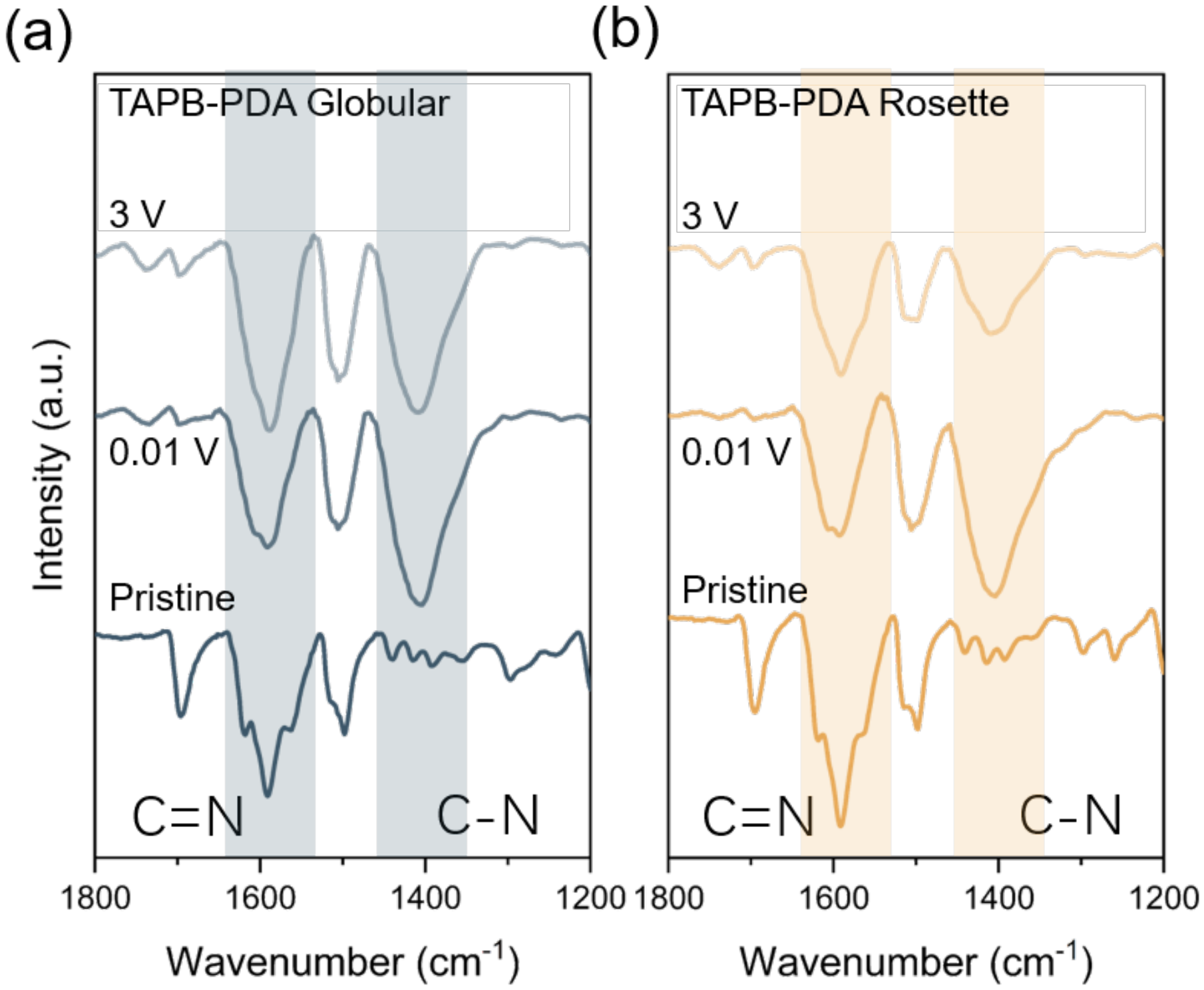

Figure S20. FTIR spectrum for (a) TAPB-PDA globular electrode and (b) TAPB-PDA rosette electrode at pristine, 0.01 V cut-off, and 3 V cut-off status.

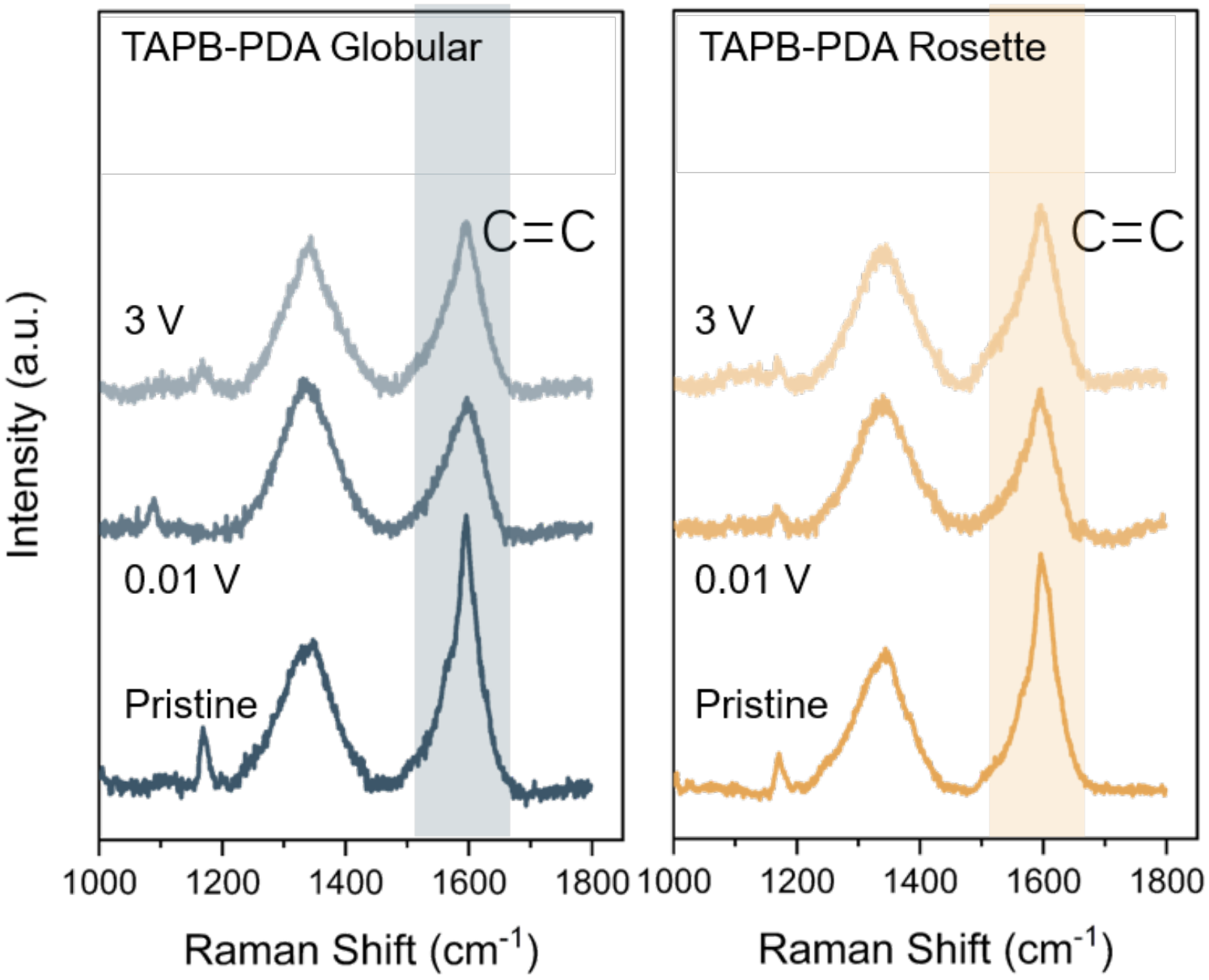

Figure S21. Raman spectrum for (a) TAPB-PDA globular electrode and (b) TAPB-PDA rosette electrode at pristine, 0.01 V cut-off, and 3 V cut-off status. Both electrodes were fabricated using Super P as the conductive additive and PVDF as the binder (COF: Super P: PVDF = 60: 30: 10).

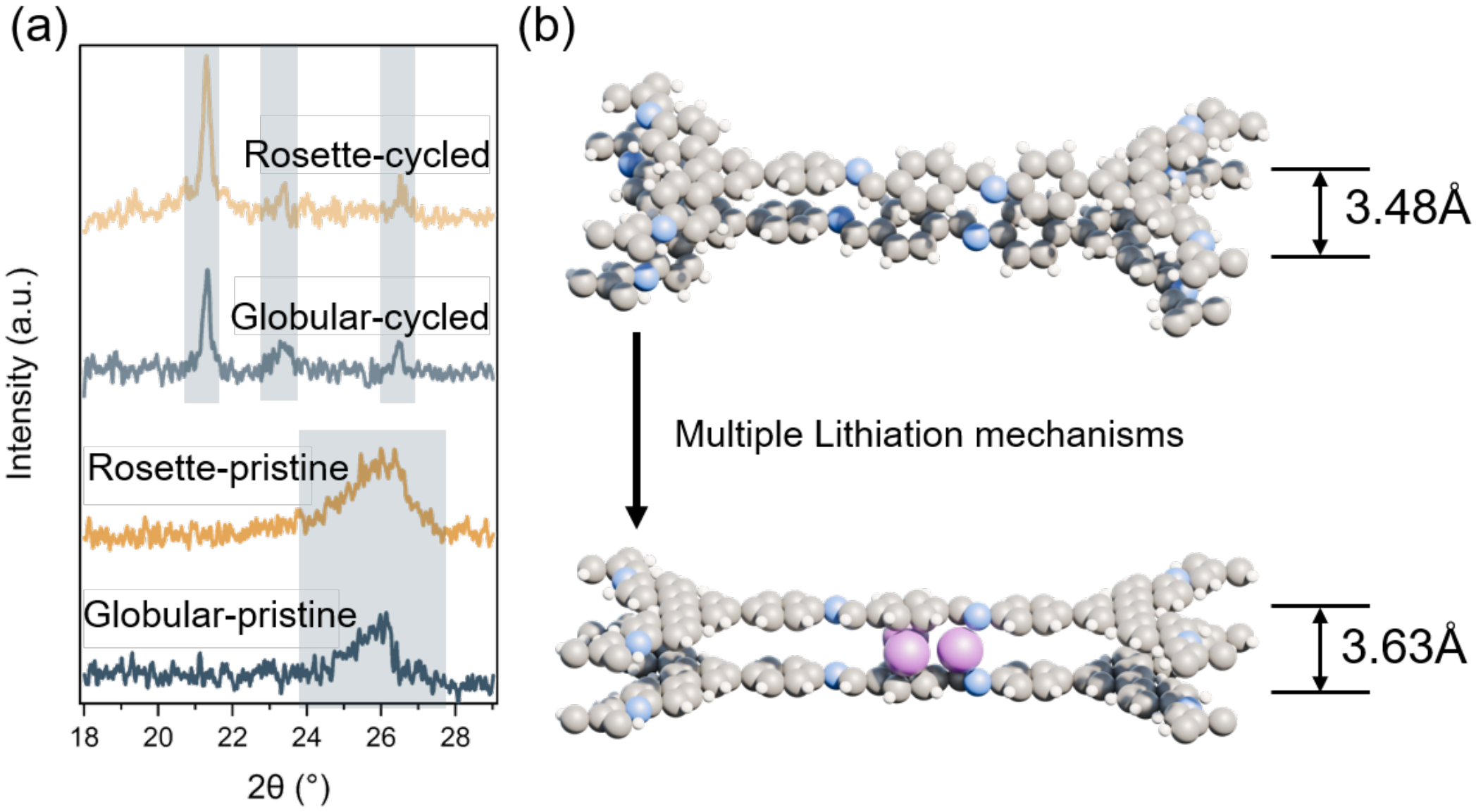

Figure S22. (a) PXRD spectrum for TAPB-PDA globular TAPB-PDA rosette electrodes before and after cycling. (b) DFT calculated stacking expansion after lithiation.

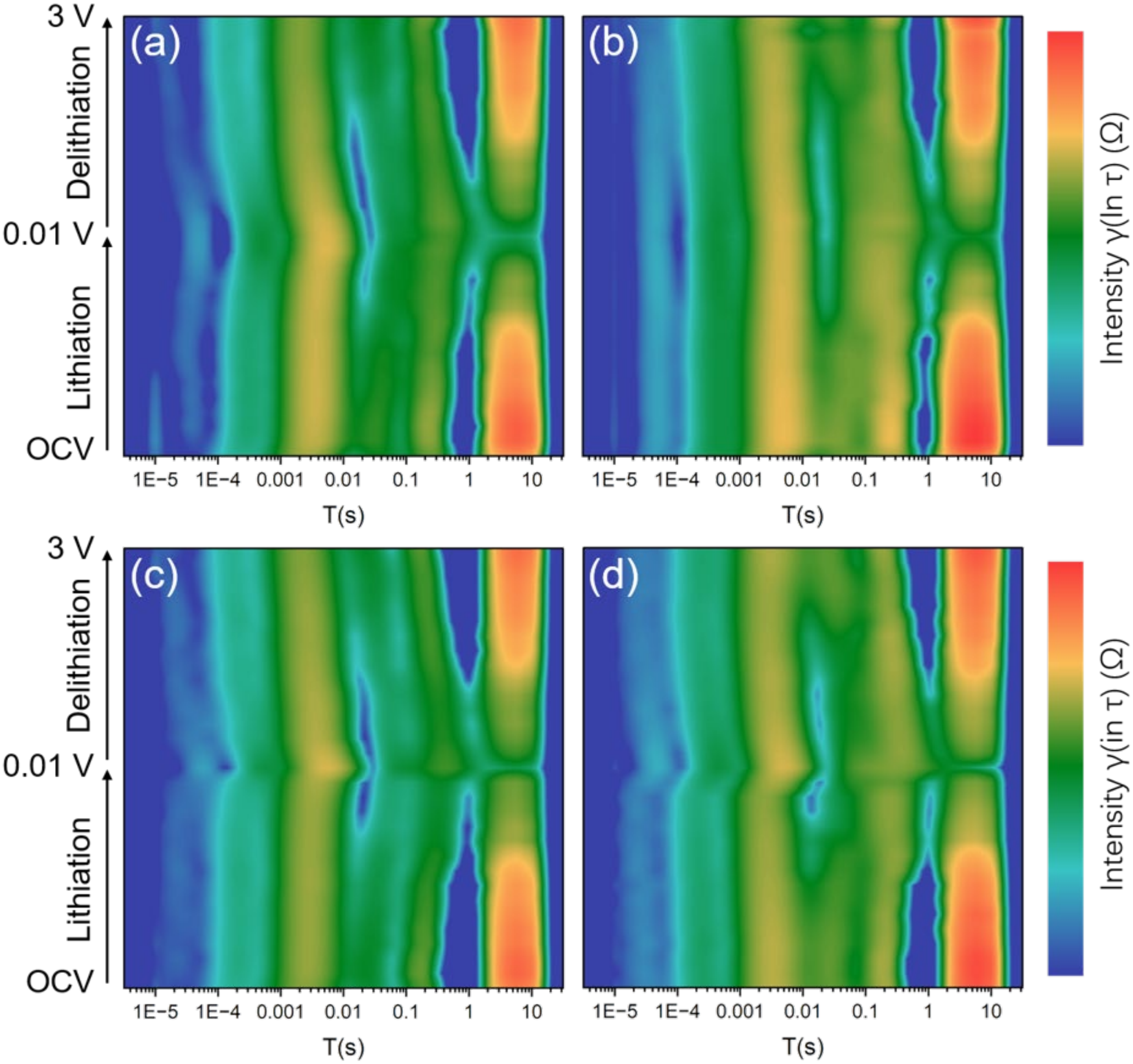

Figure S22. DRT spectra delivered from *in situ* EIS spectra for (a) TAPB-PDA globular electrode and (b) TAPB-PDA rosette electrode at the second cycle. And for (c) TAPB-PDA globular electrode and (d) TAPB-PDA rosette electrode at the fifth cycle.

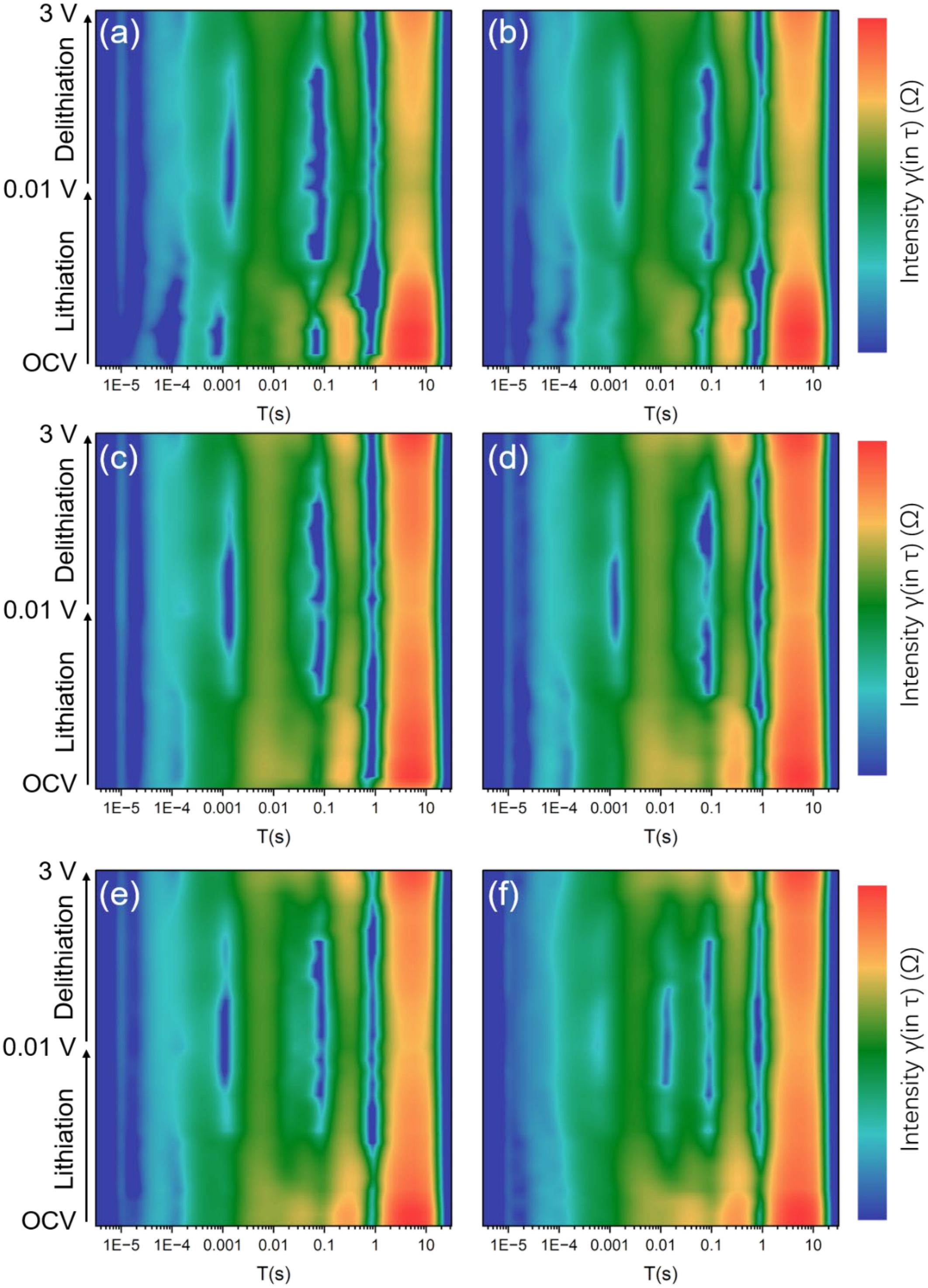

Figure S23. DRT spectra delivered from *in situ* EIS spectra for (a) TAPB-PDA globular with CMC and (b) TAPB-PDA rosette with CMC at the first cycle. (c) TAPB-PDA globular with CMC and

(d) TAPB-PDA rosette with CMC at the third cycle. And for (e) TAPB-PDA globular with CMC and (f) TAPB-PDA rosette with CMC at the fifth cycle.

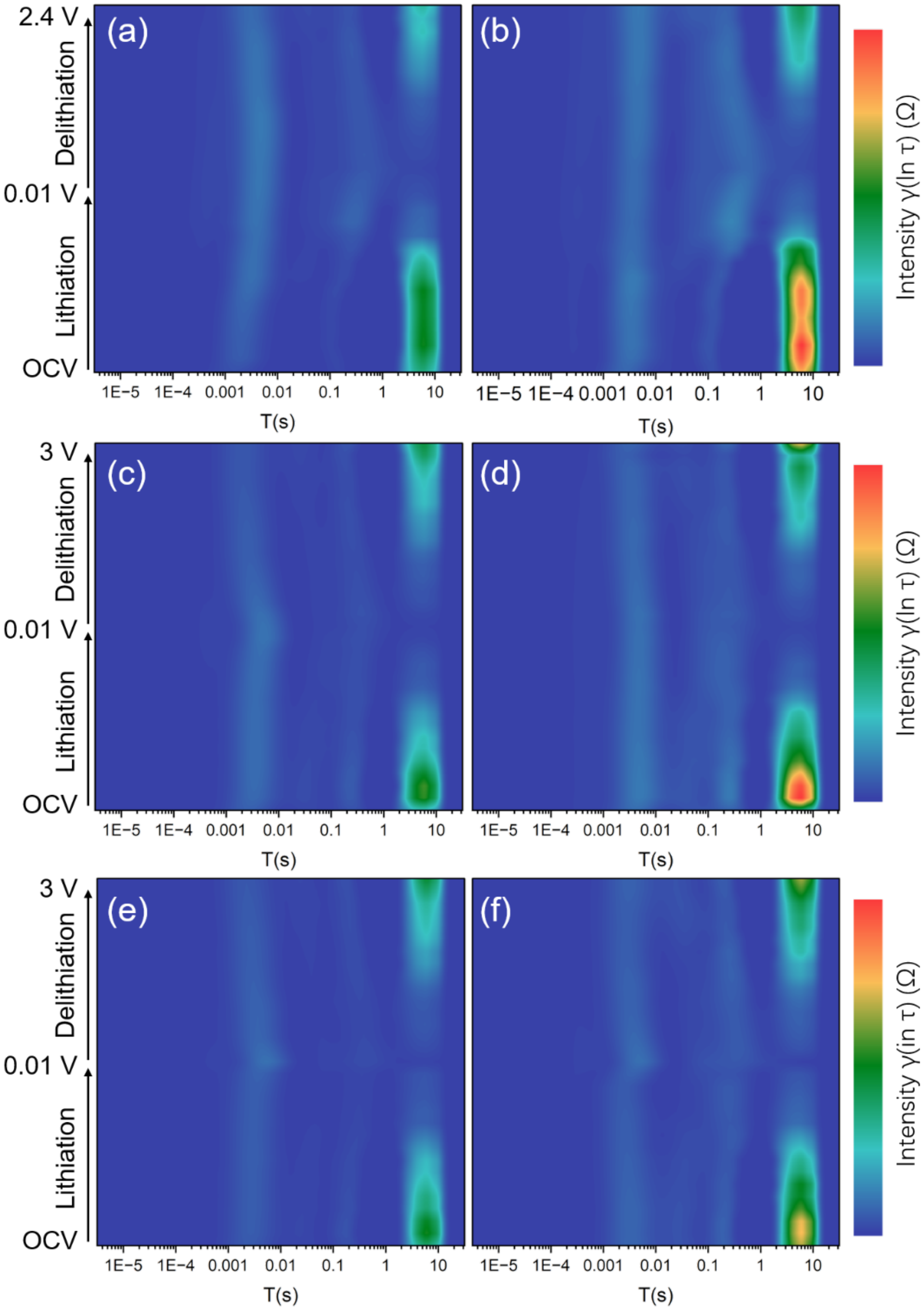

Figure S24. DRT spectra without logarithmic transformation delivered from *in situ* EIS spectra for (a) TAPB-PDA globular electrode and (b) TAPB-PDA rosette electrode at the first cycle. (c) TAPB-

PDA globular electrode and (d) TAPB-PDA rosette electrode at the second cycle. And for (e) TAPB-PDA globular electrode and (f) TAPB-PDA rosette electrode at the fifth cycle.

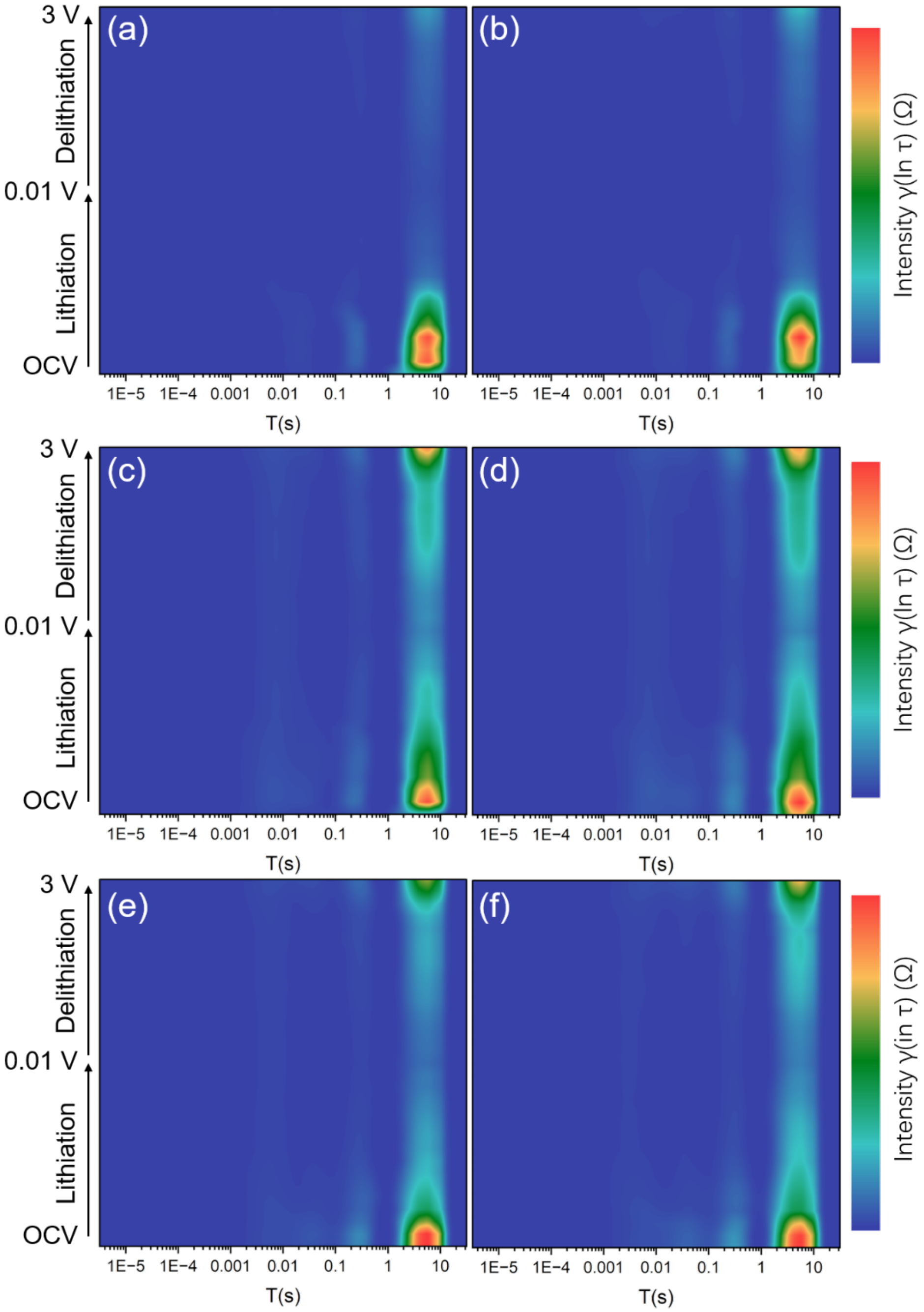

Figure S25. DRT spectra without logarithmic transformation delivered from *in situ* EIS spectra for (a) TAPB-PDA globular with CMC and (b) TAPB-PDA rosette with CMC at the first cycle. (c)

TAPB-PDA globular with CMC and (d) TAPB-PDA rosette with CMC at the third cycle. And for (e) TAPB-PDA globular with CMC and (f) TAPB-PDA rosette with CMC at the fifth cycle.

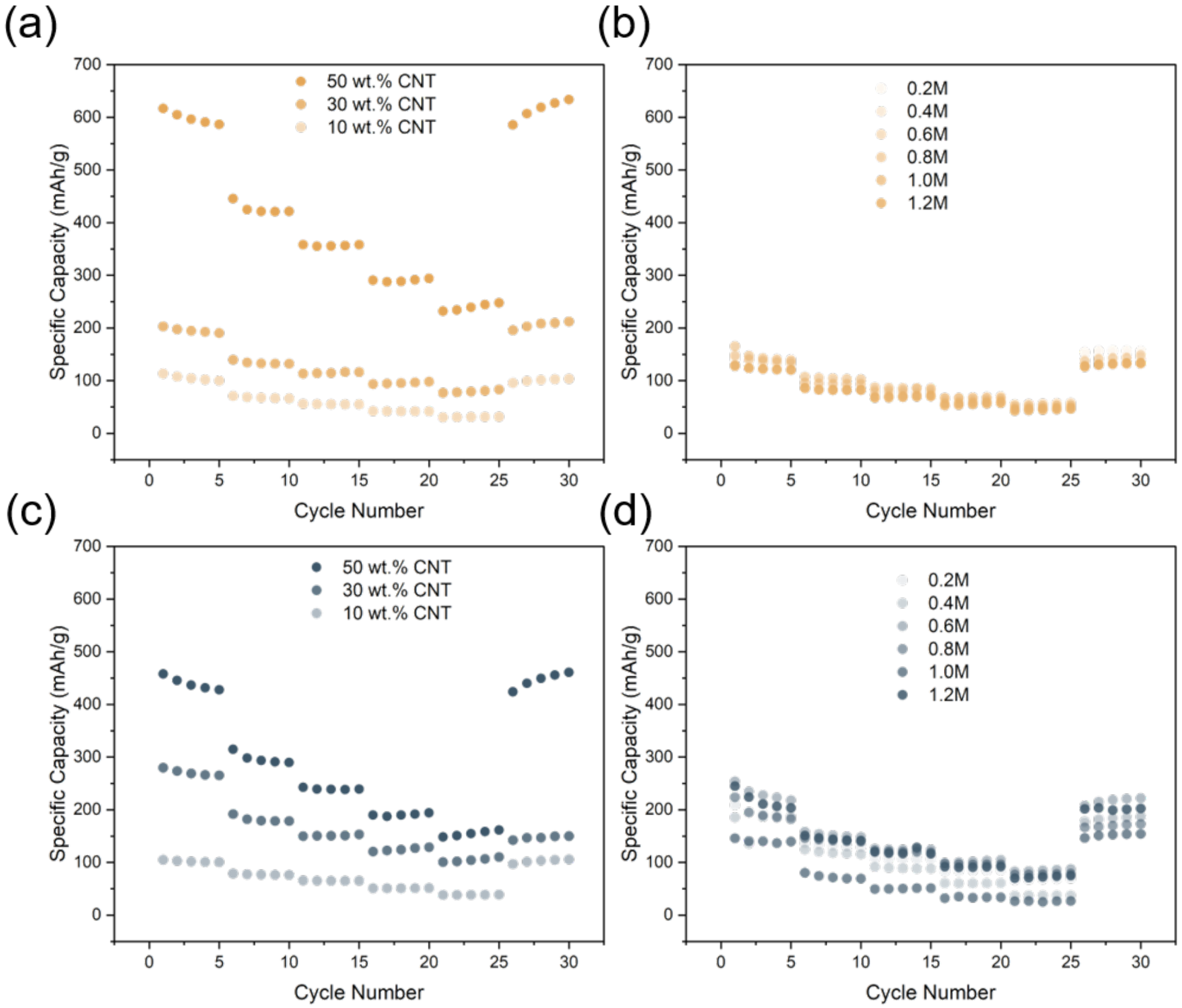

Figure S26. Rate performance for (a) TAPB-PDA rosette electrodes with different CNT content. Rate performance for (b) TAPB-PDA rosette electrodes using electrolyte with different salt concentrations. (c) TAPB-PDA globular electrodes with different CNT content. Rate performance for (d) TAPB-PDA globular electrodes using electrolyte with different salt concentrations.

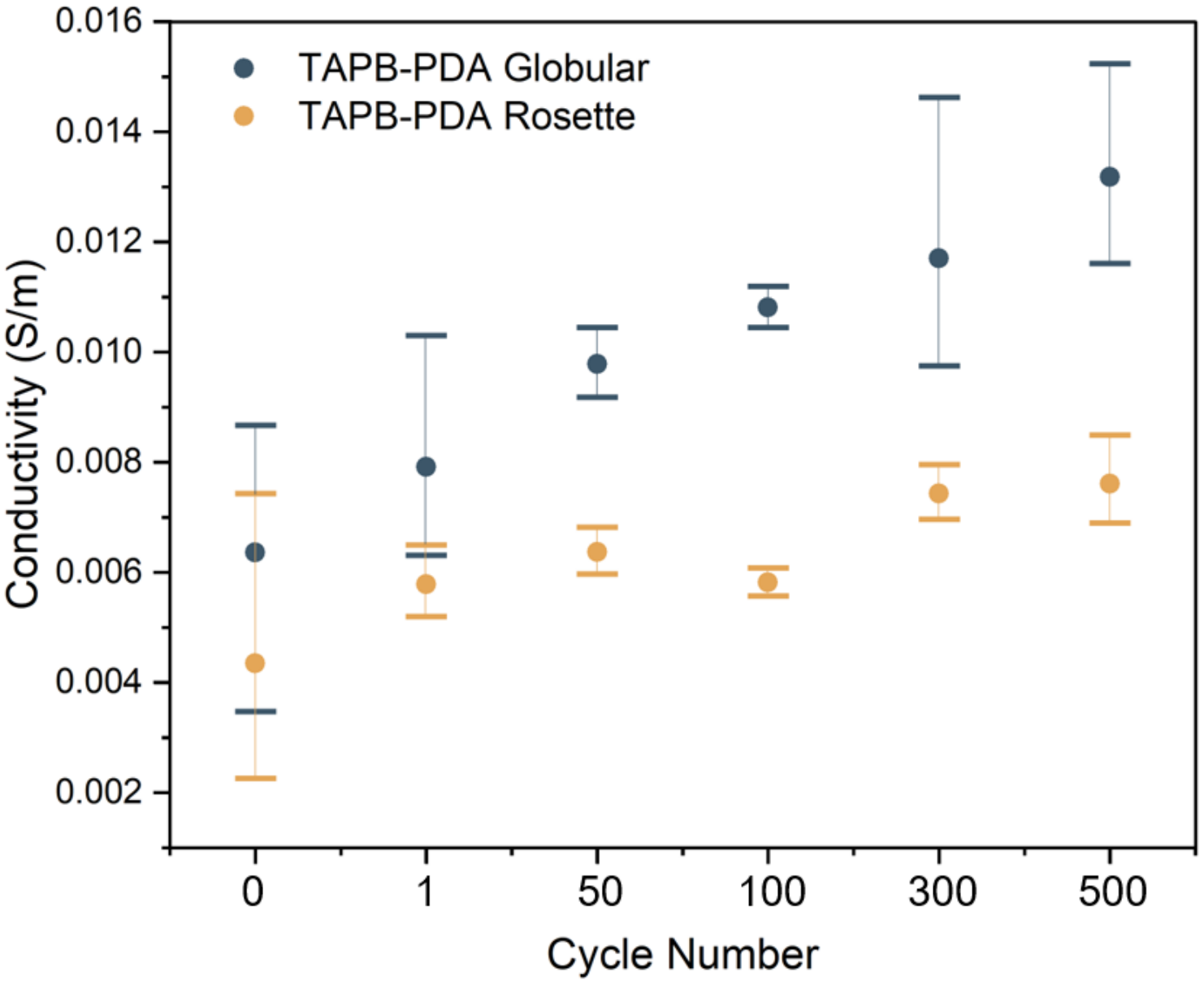

Figure S27. Electronic conductivity derived from 4-point measurements for TAPB-PDA globular and TAPB-PDA rosette electrode after different cycles.

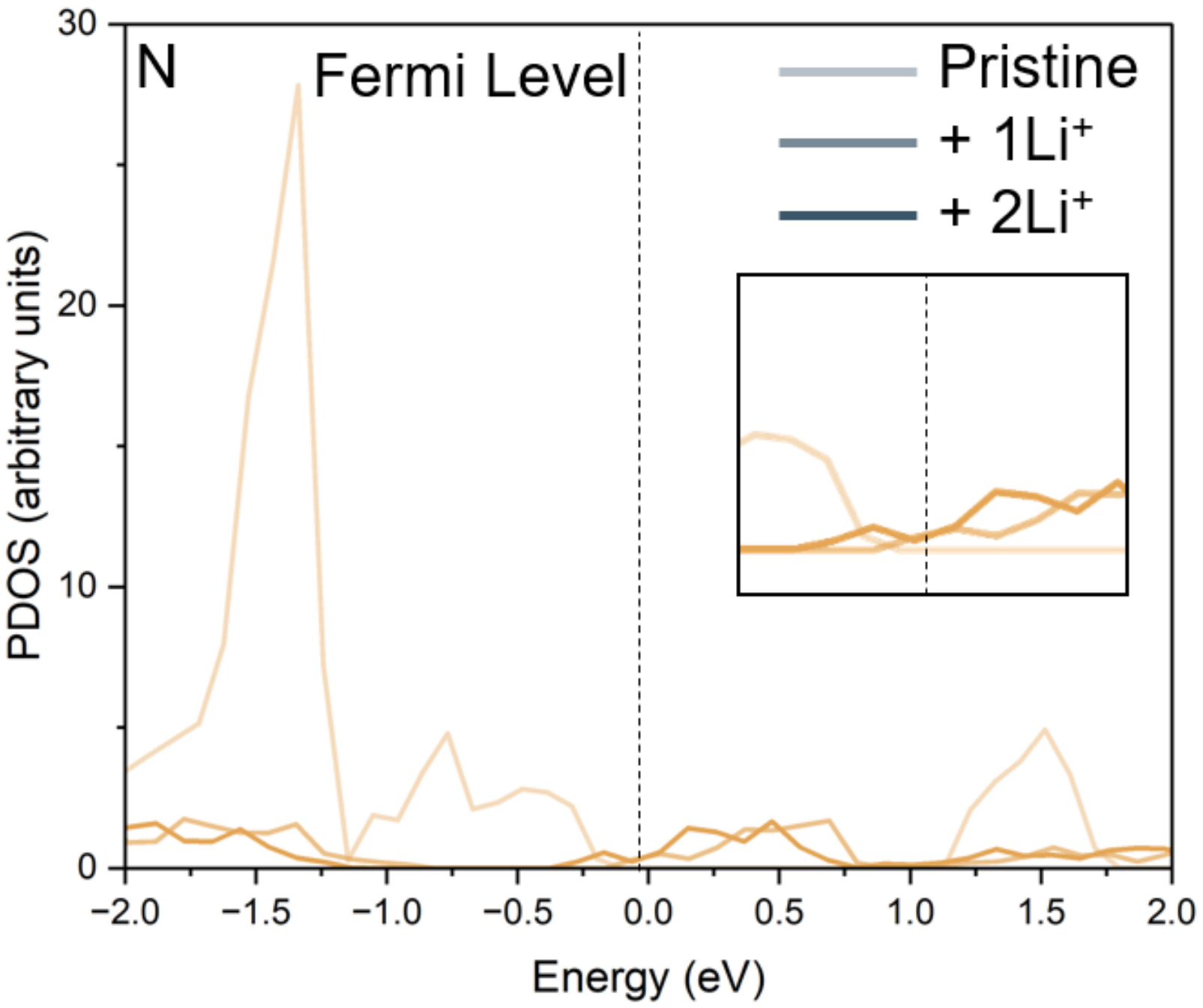

Figure S28. Carbon-projected density of states (PDOS) of pristine TAPB-PDA and lithiated models containing one or two Li ions. The Fermi level is set to 0 eV and marked by the vertical dashed line. The inset highlights the states near the Fermi level.

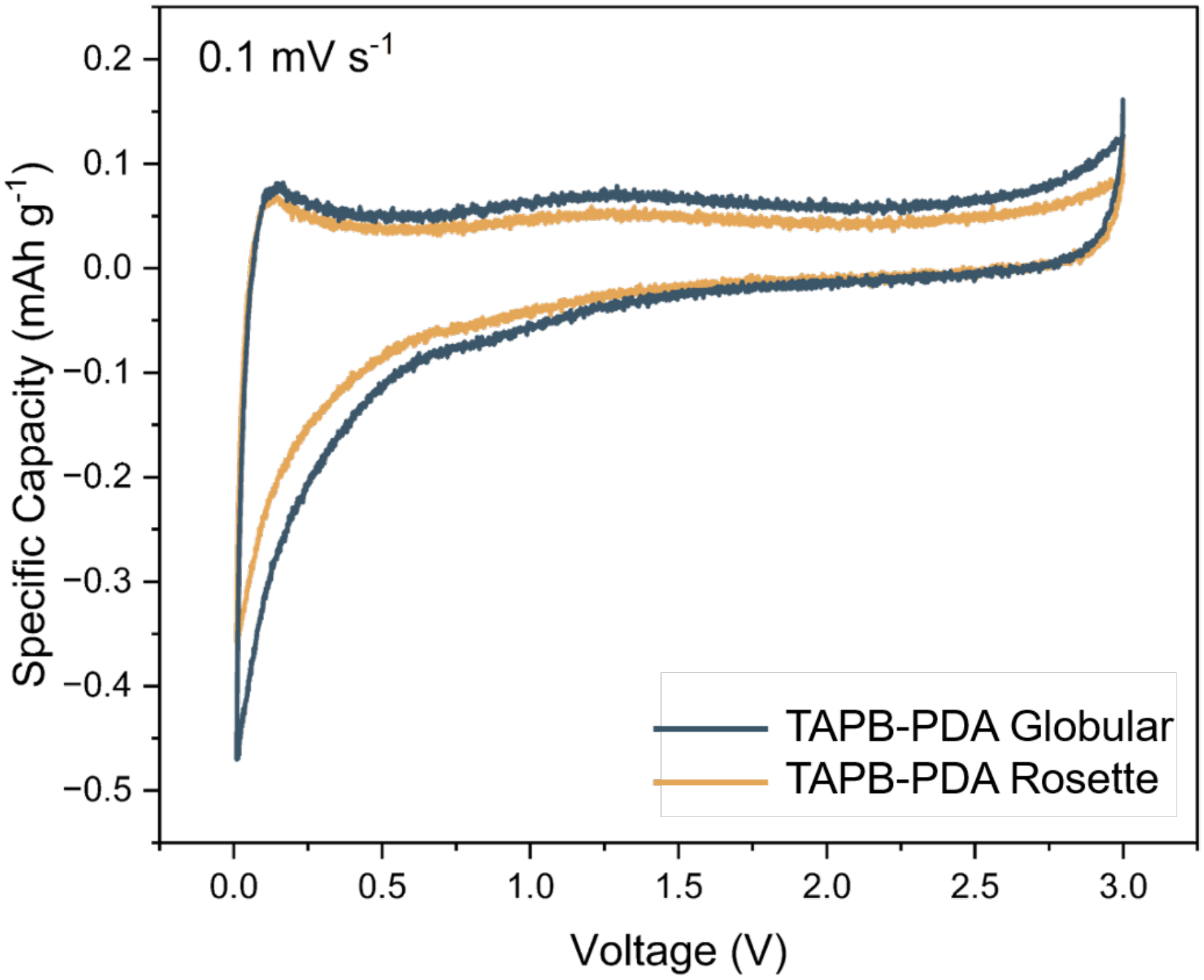

Figure S30. CV curve for TAPB-PDA globular and rosette electrodes at 0.1 mV $s^{-1}$ after 500 activation cycles at 500 mA $g^{-1}$